\documentclass[11pt]{article}
\usepackage{amsmath,amssymb,amsthm,amsxtra,overpic,bm,epsfig,color,multirow}
\usepackage{braket}
\usepackage{amsmath}
\usepackage{overpic,bm}
\usepackage{braket}
\usepackage{graphicx}
\usepackage{placeins}
\usepackage{tocloft}

\usepackage[colorlinks=true,linkcolor=blue,citecolor=blue,urlcolor=blue]{hyperref}
\usepackage{amssymb}
\usepackage{amsthm}
\usepackage{amsxtra}
\usepackage{color}
\usepackage{multirow}
\usepackage{epsfig}
\usepackage{diagbox}   % 用于斜线表头
\usepackage{amsmath}
\usepackage{booktabs}
\usepackage[]{caption}
\usepackage[column=O]{cellspace}
\usepackage{multirow}
\usepackage{cite}
\usepackage{amsfonts}  % 提供基础的花体支持
\usepackage{pifont}
\usepackage{array}     % 用于控制表格列宽和垂直居中

\numberwithin{equation}{section}
\newcommand{\RD}{\mathrm{RD}}
\newcommand{\eMD}{\mathrm{eMD}}
\newcommand{\GeV}{\,\mathrm{GeV}}
\newcommand{\eV}{\,\mathrm{eV}}

\newcommand{\diag}{\operatorname{diag}}
\newcommand{\Rrad}{\mathcal R}
\newcommand{\Szero}{\mathcal S_0}

\begin{document}
\begin{center}
{\Large Implications of a highly decoupled right-handed neutrino \\ 
\vspace{0.1cm}
for flavored and wash-in leptogenesis}
\end{center}

\vspace{0.05cm}

\begin{center}
{\bf Ding-Hui Xu, \bf Zhen-hua Zhao\footnote{Corresponding author: zhaozhenhua@lnnu.edu.cn}} \\
{ $^1$ School of Physics and Electronic Technology, Liaoning Normal University, Dalian 116029, China \\
$^2$ Center for Theoretical and Experimental High Energy Physics, \\ Liaoning Normal University, Dalian 116029, China }
\end{center}

\vspace{0.2cm}

\begin{abstract}
A highly decoupled right-handed neutrino (RHN) can induce an early matter-dominated (eMD) epoch if it is initially abundant and sufficiently long-lived. 
We investigate its implications for leptogenesis in the type-I seesaw framework, by employing a common comoving variable formulation for the decoupling of either the lightest RHN $N_1$ or the heaviest RHN $N_3$. Taking unflavored leptogenesis as a reference, we study purely flavored leptogenesis in the real and purely imaginary Casas--Ibarra (CI) branches and under the $\mu$--$\tau$ reflection symmetry. 
For a decoupled $N_1$, the minimum asymmetry-generating RHN mass $M_2$ approximately follows $M_{2,\min}\propto m_1^{-1/2}$ when asymmetry production precedes a prolonged eMD epoch. For a decoupled $N_3$, the minimum asymmetry-generating RHN mass $M_1$ exhibits a nontrivial dependence on both $m_1$ and $M_3$ owing to modified decay and washout efficiencies, shifted flavor-regime boundaries and entropy production. We also investigate the competition between electron Yukawa equilibration and RHN decay rates in the $N_3$-decoupled scenario, finding that eMD can open lower-temperature candidate regions for wash-in leptogenesis. These results illustrate how a weakly coupled neutrino sector can alter the mass requirements and flavor conditions for leptogenesis.
\end{abstract}

\newpage
\begingroup
\hypersetup{linktoc=page,linkcolor=blue}
\noindent\rule{\textwidth}{0.6pt}
\tableofcontents
\vspace{0.3cm}
\noindent\rule{\textwidth}{0.6pt}
\endgroup

\section{Introduction}\label{sec:introduction}
Neutrino oscillation experiments have established the existence of nonzero neutrino masses~\cite{Esteban2024}, while cosmological observations reveal a baryon asymmetry of the Universe (BAU), characterized by a baryon-to-entropy ratio $Y_B^{\rm obs}=8.69\times10^{-11}$~\cite{Planck2018}. Neither the origin of neutrino masses nor the observed BAU can be accounted for within the Standard Model (SM) of particle physics, motivating physics beyond the SM~\cite{Xing:2020ijf,BodekerBuchmuller2021}. The type-I seesaw mechanism provides a natural explanation for the smallness of neutrino masses by introducing heavy Majorana right-handed neutrinos (RHNs), which are SM gauge singlets and interact with the SM lepton and Higgs doublets through Yukawa couplings~\cite{Minkowski1977,GellMann1979,Yanagida1979,Mohapatra1980,Schechter1980}. The same extension offers a mechanism for generating the BAU through leptogenesis~\cite{FukugitaYanagida1986,DavidsonNardiNir2008}: CP-violating, out-of-equilibrium decays of the RHNs generate a $B-L$ asymmetry, part of which is subsequently converted into a baryon asymmetry by electroweak sphaleron processes that violate $B+L$ while conserving $B-L$~\cite{HarveyTurner1990,DOnofrio2014}.

Since neutrino oscillation data require only two independent neutrino mass-squared differences, they can be accommodated within a minimal seesaw with only two RHNs~\cite{XingZhao2021}. In a three-RHN realization, the additional RHN may therefore be highly decoupled from the seesaw mechanism. Although its contribution to neutrino mass generation and leptogenesis is negligible, its cosmological role need not be negligible if it is initially abundant~\cite{KingRoshanShow2026}. Owing to its feeble Yukawa couplings, such an RHN can be sufficiently long-lived to dominate the energy density of the Universe after becoming nonrelativistic, giving rise to an early matter-dominated (eMD) epoch. For a highly decoupled RHN, its decay width is proportional to the lightest light neutrino mass, thereby relating the duration of the eMD epoch to the absolute neutrino mass scale. As detailed in Section~\ref{sec:cosmo_impacts}, this modified cosmological history has three potentially important consequences for leptogenesis: (a) entropy production from the late decays of the decoupled RHN would dilute the previously generated lepton asymmetry, (b) an enhanced Hubble expansion rate during the eMD epoch would modify the efficiency of generation and washout of the lepton asymmetry, (c) and the equilibration temperatures of the charged-lepton Yukawa interactions can be shifted to lower values.

The implications of nonstandard cosmological expansion histories for leptogenesis have been investigated in fast-expanding and non-instantaneous reheating cosmologies~\cite{ChenBanikLiu2020,DattaRoshanSil2023,DattaRoshanSil2024}. More specifically, Ref.~\cite{RoshanShow2026} showed that a highly decoupled RHN can delay charged-lepton Yukawa equilibration through an eMD epoch. 
Ref.~\cite{KingRoshanShow2026} subsequently extended this framework to the decoupling of either the lightest or the heaviest RHN in a gauged $U(1)_{B-L}$ model, demonstrating that the observed BAU can be reproduced in both scenarios despite the entropy dilution induced by the decay of the decoupled RHN.
The leptogenesis analysis in that work focused on the unflavored regime. 
Complementary work on global and local $U(1)_{B-L}$ cosmic strings has investigated RHN-induced eMD, entropy dilution in leptogenesis and the associated imprints on the gravitational-wave spectrum~\cite{DattaGhoshalSpaldingWhite2026}. 

An important question that remains to be addressed in the highly decoupled RHN framework is how delayed charged-lepton Yukawa equilibration affects the leptogenesis mechanisms that rely essentially on flavor-dependent dynamics.
Motivated by this question, we extend the analysis of Ref.~\cite{KingRoshanShow2026} by following the successive equilibration of the tau, muon and electron Yukawa interactions as the Universe cools. Their equilibration is governed by the competition between the corresponding interaction rates $\langle\Gamma_\alpha\rangle$ ($\alpha=e,\mu,\tau$) and the Hubble expansion rate $H$. Hence the flavor regime of leptogenesis is not determined by the mass of the asymmetry-generating RHN alone, but also depends on the cosmological background modified by the decoupled RHN. We investigate the resulting viability and parameter constraints of different leptogenesis mechanisms while accounting for the modified leptogenesis dynamics and entropy production. Taking unflavored leptogenesis as a reference, our analysis proceeds from the onset of tau flavor resolution to the resolution of the muon flavor and finally to the equilibration of the electron Yukawa interaction.

First, the equilibration of the tau Yukawa interaction resolves the tau flavor from the coherent electron--muon direction, allowing the two flavor asymmetries to undergo different washout effects~\cite{Nardi2006,Abada2006,Dev2018}. This opens the possibility of purely flavored leptogenesis, in which a net $B-L$ asymmetry can be generated through flavor-dependent washout effects (referred to as flavor effects) despite a vanishing total CP asymmetry for RHN decays~\cite{Pascoli2007,AristizabalMunozNardi2009,MolinaroPetcov2009}. 
We investigate whether the interplay between flavor-dependent CP asymmetries and washout effects can reproduce the observed BAU in the presence of entropy dilution, and how the modified cosmological background constrains the range of RHN masses for this mechanism to be viable.

Furthermore, the subsequent equilibration of the muon Yukawa interaction is of particular significance for leptogenesis under the $\mu$--$\tau$ reflection symmetry~\cite{HarrisonScott2002,XingZhao2016,Xing2023}. This symmetry enforces a vanishing electron flavor CP asymmetry, opposite muon and tau flavor CP asymmetries, and equal muon and tau flavor projectors. Consequently, the net asymmetry vanishes in the unflavored regime and also in the fully resolved three-flavor regime with equal washout rates for the muon and tau flavors, whereas successful leptogenesis is possible in the two-flavor regime~\cite{MohapatraNishi2015,NishiFong2020}. A delay in muon Yukawa equilibration can thus allow this mechanism to operate at temperatures for which the three-flavor cancellation would otherwise apply, while a delay in tau Yukawa equilibration can suppress it. This motivates us to investigate the viability of the $\mu$--$\tau$ reflection symmetric leptogenesis in the modified cosmological background, where the dynamical flavor-regime boundaries can affect not only the magnitude of the asymmetry but also the operation of the mechanism itself.

Finally, the electron Yukawa interaction equilibrates at much lower temperatures than those of the tau and muon~\cite{BodekerSchroder2019}. Before electron Yukawa equilibration, the right-handed electron asymmetry can be approximately conserved. In the presence of such an asymmetry, RHN-mediated lepton-number-violating (LNV) interactions can convert it into a nonzero $B-L$ asymmetry even without a CP-violating RHN decay source, as proposed in wash-in leptogenesis~\cite{Domcke2021,MojahedSchmitzWilken2025}. While the viable parameter regions of wash-in leptogenesis have been investigated in the standard radiation-dominated (RD) cosmology, the delayed electron Yukawa equilibration in the present framework motivates reconsidering the temperature interval over which the mechanism may operate. An enhanced expansion rate of the Universe both prolongs the protection of the right-handed electron asymmetry and suppresses RHN interaction rates relative to expansion. We investigate whether the competition between these two effects can open candidate wash-in leptogenesis regions at lower temperatures and smaller RHN masses.

For our quantitative analysis, we adopt the two decoupling scenarios of Ref.~\cite{KingRoshanShow2026} within a common comoving-variable formulation. In Case I, the lightest RHN $N_1$ is highly decoupled and the lepton asymmetry is mainly generated from the decays of the next-to-lightest RHN $N_2$. In this case, the asymmetry produced by $N_2$ will be diluted by subsequent entropy injection from the late decays of $N_1$. 
In Case II, the heaviest RHN $N_3$ is highly decoupled and the lepton asymmetry is mainly generated from the decays of $N_1$. In this case, the eMD epoch can overlap with $N_1$ leptogenesis, modifying the leptogenesis and washout efficiencies as well as the boundaries between different flavor regimes. The entropy release from $N_3$ decays can occur either during $N_1$ leptogenesis or after its freeze-out.
Beyond illustrative benchmark points, we systematically determine the minimum asymmetry-generating RHN mass as a function of the lightest light-neutrino mass and the mass of the decoupled RHN. For both scenarios, we perform the analysis for unflavored leptogenesis, the purely flavored leptogenesis and the $\mu$--$\tau$ reflection symmetric scenario. The wash-in leptogenesis analysis is only performed in Case II.

The remainder of this paper is organized as follows. Section~\ref{sec:framework} introduces the theoretical framework for our study, including specifying the Yukawa structures with a highly decoupled RHN, formulating the cosmological evolution in the presence of a decoupled RHN. Section~\ref{sec:cosmo_impacts} clarifies the potential impacts of a highly decoupled RHN on leptogenesis. Sections~\ref{sec:decoupled_n1} and \ref{sec:decoupled_n3} present the studies of the two decoupling scenarios, respectively. Section~\ref{sec:conclusion} summarizes our main results.

\section{Theoretical framework}
\label{sec:framework}
\subsection{Yukawa structures with a highly decoupled RHN}
\label{sec:yukawa}
In the highly decoupled RHN framework of Ref.~\cite{KingRoshanShow2026}, the neutrino Yukawa coupling matrix $Y_\nu$ can be expressed in the CI parametrization form~\cite{CasasIbarra2001}:
\begin{equation}
 Y_\nu=\frac{\sqrt2}{v}U\sqrt{D_m}R^T\sqrt{D_M}.
 \label{eq:ci}
\end{equation}
Here $v=246\GeV$ is the Higgs vacuum expectation value (VEV), $U$ is the Pontecorvo--Maki--Nakagawa--Sakata (PMNS) mixing matrix, $D_m=\diag(m_1,m_2,m_3)$ and $D_M=\diag(M_1,M_2,M_3)$ are the diagonal light- and heavy-neutrino mass matrices, respectively, with $M_1<M_2<M_3$, and $R$ is a complex orthogonal matrix satisfying $RR^T=\mathbb I$. For Majorana neutrinos, $U$ is parametrized by three mixing angles $\theta_{12}$, $\theta_{13}$ and $\theta_{23}$, the Dirac phase $\delta$ and two Majorana phases $\rho$ and $\sigma$~\cite{Maki1962}:
\begin{equation}
 U=\begin{pmatrix}
 c_{12}c_{13} & s_{12}c_{13} & s_{13}e^{-i\delta}\\
 -s_{12}c_{23}-c_{12}s_{23}s_{13}e^{i\delta} & c_{12}c_{23}-s_{12}s_{23}s_{13}e^{i\delta} & s_{23}c_{13}\\
 s_{12}s_{23}-c_{12}c_{23}s_{13}e^{i\delta} & -c_{12}s_{23}-s_{12}c_{23}s_{13}e^{i\delta} & c_{23}c_{13}
 \end{pmatrix}
 \begin{pmatrix}
 e^{i\rho}&0&0\\0&e^{i\sigma}&0\\0&0&1
 \end{pmatrix},
 \label{eq:pmns}
\end{equation}
where $c_{ij}=\cos\theta_{ij}$ and $s_{ij}=\sin\theta_{ij}$.

The light Majorana neutrino sector contains nine physical parameters: three masses, three mixing angles and three CP phases. Neutrino oscillation experiments have determined the three mixing angles and two independent mass-squared differences $\Delta m_{ij}^2\equiv m_i^2-m_j^2$ with relatively good precision, while the Dirac phase $\delta$ remains poorly constrained. The absolute neutrino mass scale and the two Majorana phases cannot be determined from oscillation data. 
To date, two light-neutrino mass orderings are possible: normal ordering (NO), $m_1<m_2<m_3$, and inverted ordering (IO), $m_3<m_1<m_2$. Motivated by the recent preference for NO from JUNO in combination with long-baseline accelerator neutrino data~\cite{JUNO2026Ordering}, we restrict our analysis to NO and adopt the best-fit values of the mixing angles and mass-squared differences from NuFIT 6.0~\cite{Esteban2024}:
\begin{equation}
\begin{aligned}
 \sin^2\theta_{12}&=0.307,\qquad
 \sin^2\theta_{23}=0.561,\qquad
 \sin^2\theta_{13}=0.02195,\\
 \Delta m_{21}^2&=7.49\times10^{-5}\,\mathrm{eV}^2,\qquad
 \Delta m_{31}^2=2.534\times10^{-3}\,\mathrm{eV}^2.
\end{aligned}
\label{eq:nufit_no_bestfit}
\end{equation}
In our numerical analysis, the Dirac CP phase $\delta$ is allowed to vary freely over the range $[0,2\pi]$, unless its value is fixed by the $\mu$--$\tau$ reflection symmetry.

Then, we adopt the two decoupling scenarios established in Ref.~\cite{KingRoshanShow2026}: a weakly coupled $N_1$ (Case I) or $N_3$ (Case II). In the NO case, the corresponding CI rotation matrices $R$ that align the decoupled RHN state with the lightest light-neutrino are taken:
\begin{equation}
 R_{\rm I}=\begin{pmatrix}
 1&0&0\\
 0&\cos\theta_R&\sin\theta_R\\
 0&-\sin\theta_R&\cos\theta_R
 \end{pmatrix},\qquad
 R_{\rm II}=\begin{pmatrix}
 0&\cos\theta_R&\sin\theta_R\\
 0&-\sin\theta_R&\cos\theta_R\\
 1&0&0
 \end{pmatrix},
 \label{eq:ci_no_textures}
\end{equation}
where $\theta_R=a_R+ib_R$ is a complex angle in general. We denote the decoupled, asymmetry-generating and remaining RHNs by $N_d$, $N_i$ and $N_j$, respectively, as specified in Table~\ref{tab:cases}. For the formulation of a common dynamical framework, the corresponding Yukawa columns can be written as
\begin{align}
 (Y_\nu)_{\alpha d}&=\frac{\sqrt{2M_dm_1}}{v}U_{\alpha1},\\
 (Y_\nu)_{\alpha i}&=\frac{\sqrt{2M_i}}{v}\left(U_{\alpha2}\sqrt{m_2}\cos\theta_R+U_{\alpha3}\sqrt{m_3}\sin\theta_R\right),\\
 (Y_\nu)_{\alpha j}&=\frac{\sqrt{2M_j}}{v}\left(-U_{\alpha2}\sqrt{m_2}\sin\theta_R+U_{\alpha3}\sqrt{m_3}\cos\theta_R\right).
 \label{eq:aligned_yukawa_columns}
\end{align}

\begin{table}[htbp]
\centering
\caption{Common indexing of the two highly decoupling scenarios.}
\label{tab:cases}
\begin{tabular}{lllll}\toprule
Case & $N_d$ & $N_i$ & $N_j$ & Mass constraint\\\midrule
I & $N_1$ & $N_2$ & $N_3$ & $M_3=10 M_2$\\
II & $N_3$ & $N_1$ & $N_2$ & $M_2=3 M_1$\\
\bottomrule
\end{tabular}
\end{table}

Since $\rho$ does not enter the coupled columns in Eq.~\eqref{eq:aligned_yukawa_columns}, we simply set it to zero. The common indexing separates the weakly coupled RHN state affecting the cosmological background evolution from the coupled pair RHN responsible for leptogenesis. We use this separation below to formulate a single set of evolution equations applicable to both cases.

\subsection{Cosmological evolution in the presence of a decoupled RHN}
\label{sec:kinetic_framework}
\subsubsection*{A. Boltzmann equations in energy densities}
With the Yukawa structures specified above, we describe the cosmological evolution and asymmetry generation in both scenarios using the common indices $d$, $i$ and $j$. We assume that $N_d$ was initially in thermal equilibrium with the SM plasma, for instance through $U(1)_{B-L}$ interactions~\cite{KingRoshanShow2026,DattaGhoshalSpaldingWhite2026}. After decoupling while relativistic, $N_d$ remains out of equilibrium owing to its feeble Yukawa couplings. If sufficiently long-lived, it can become nonrelativistic and dominate the energy density of the Universe before decaying. The decay width of $N_k$ is conveniently expressed in terms of its effective neutrino mass,
\begin{equation}
 \Gamma_k=\frac{M_k(Y_\nu^\dagger Y_\nu)_{kk}}{8\pi}=\frac{M_k^2\widetilde m_k}{4\pi v^2},\qquad \widetilde m_k\equiv\frac{v^2(Y_\nu^\dagger Y_\nu)_{kk}}{2M_k}.
 \label{eq:width_general}
\end{equation}
For the Yukawa structures in Eq.~\eqref{eq:aligned_yukawa_columns}, one obtains
\begin{equation}
 \begin{aligned}
 \widetilde m_d&=m_1,\qquad \Gamma_d=\frac{M_d^2m_1}{4\pi v^2},\\
 \widetilde m_i&=m_2|\cos\theta_R|^2+m_3|\sin\theta_R|^2.
 \end{aligned}
 \label{eq:widthd}
\end{equation}
For fixed $M_d$, a smaller $m_1$ implies a longer lifetime $\Gamma_d^{-1}$ for the decoupled RHN. For the asymmetry-generating RHN, $\Gamma_i\propto\widetilde m_i$ at fixed $M_i$, so that $\widetilde m_i$ controls the overall strength of both its decays and inverse decays.

We first determine the cosmological background. With the index assignment of Table~\ref{tab:cases}, the evolution of $N_d$ and SM radiation is governed by the coupled Boltzmann equations~\cite{KingRoshanShow2026}:
\begin{align}
 a\frac{d\rho_{N_d}}{da}+F_d\rho_{N_d}
 &=-\frac{\Gamma_d}{H}\rho_{N_d},\label{eq:original_rhod}\\
 a\frac{d\rho_R}{da}+4\rho_R
 &=+\frac{\Gamma_d}{H}\rho_{N_d}.\label{eq:original_rhor}
\end{align}
Here $a$ is the cosmic scale factor, $H$ is the Hubble expansion rate, $\rho_{N_d}$ and $\rho_R$ are the energy densities of the decoupled RHN and SM radiation, respectively, and $\Gamma_d$ is its decay width in Eq.~\eqref{eq:widthd}. We take $F_d=4$ for $T>M_d$ and $F_d=3$ for $T\leq M_d$, corresponding to the relativistic and nonrelativistic limits of the redshift of $\rho_{N_d}$, where $T$ is the temperature of the thermal bath. The Hubble expansion rate is given by
\begin{equation}
 H^2=\frac{\rho_R+\rho_{N_d}}{3M_P^2},
 \label{eq:original_hubble}
\end{equation}
where $M_P=2.4\times10^{18}\GeV$ is the reduced Planck mass. The temperature follows from the radiation energy density,
\begin{equation}
 T(a)=\left[\frac{30}{\pi^2g_*}\right]^{1/4}\rho_R(a)^{1/4},
 \label{eq:original_temperature}
\end{equation}
where $g_*=106.75$ is the effective number of relativistic degrees of freedom in the SM. These background equations apply to both scenarios, with $d=1$ in Case I and $d=3$ in Case II.

In this background, we consider the $B-L$ asymmetry generated by $N_i$ decays, with $i=2$ in Case I and $i=1$ in Case II. For the adopted Yukawa structures, only the remaining coupled state $N_j$ contributes to the CP asymmetries of $N_i$ decays, since $(Y_\nu^\dagger Y_\nu)_{id}=(Y_\nu^\dagger Y_\nu)_{jd}=0$. With $r_{ji}=M_j^2/M_i^2$, the flavor-dependent CP asymmetries are expressed as~\cite{Covi1996,Abada2006,DavidsonNardiNir2008}
\begin{equation}
\varepsilon_{i\alpha} = \frac{1}{8\pi(Y_\nu^\dagger Y_\nu)_{ii}}\sum_{j\ne i} \left\{\operatorname{Im}\left[(Y_\nu^*)_{\alpha i}(Y_\nu)_{\alpha j} (Y_\nu^\dagger Y_\nu)_{ij}\right]f\left(r_{ji}\right) + \operatorname{Im}\left[(Y_\nu^*)_{\alpha i}(Y_\nu)_{\alpha j} (Y_\nu^\dagger Y_\nu)^{*}_{ij}\right]g\left(r_{ji}\right) \right\}.
\label{eq:epsfl}
\end{equation}
Here $f(x)=\sqrt x\left[1+\frac{1}{1-x}-(1+x)\ln\left(1+\frac1x\right)\right]$ and $g(x)=\frac{1}{1-x}$ are the loop functions arising from vertex and self-energy corrections to the decay of $N_i$. Summing over flavors gives the total CP asymmetry,
\begin{equation}
 \varepsilon_i=\sum_\alpha\varepsilon_{i\alpha}=\frac{\operatorname{Im}\bigl[(Y_\nu^\dagger Y_\nu)_{ij}^{\,2}\bigr]}{8\pi(Y_\nu^\dagger Y_\nu)_{ii}}f(r_{ji}).
 \label{eq:eps_total}
\end{equation}

In the unflavored regime, the evolution of $N_i$ and the $B-L$ asymmetry is described by the Boltzmann equations~\cite{KingRoshanShow2026}:
\begin{align}
 a\frac{d\rho_{N_i}}{da}+F_i\rho_{N_i}
 &=-\frac{\langle\Gamma_i\rangle}{H}
 (\rho_{N_i}-\rho_{N_i}^{\rm eq}),
 \label{eq:original_rhoi} \\
 a\frac{dn_\Delta}{da}+3n_\Delta
 &=-\frac{\langle\Gamma_i\rangle}{H}
 \left[\frac{\varepsilon_i}{M_i}(\rho_{N_i}-\rho_{N_i}^{\rm eq})
 +\frac{n_{N_i}^{\rm eq}}{2n_\ell^{\rm eq}}n_\Delta\right].
 \label{eq:original_charge}
\end{align}
Here $\rho_{N_i}$ and $\rho_{N_i}^{\rm eq}$ denote the actual and equilibrium energy densities of $N_i$, respectively, $n_\Delta\equiv n_{B-L}$ is the net $B-L$ number density, and $n_{N_i}^{\rm eq}$ and $n_\ell^{\rm eq}$ are the equilibrium number densities of $N_i$ and the lepton doublet, respectively. Similar to $N_d$, we take $F_i=4$ for $T>M_i$ and $F_i=3$ for $T\leq M_i$. In the Maxwell--Boltzmann approximation, the thermally averaged decay width is $\langle\Gamma_i\rangle=\Gamma_i K_1(z_i)/K_2(z_i)$, where $z_k\equiv M_k/T$, $\Gamma_i$ is given by Eq.~\eqref{eq:width_general}, and $K_n$ denotes the modified Bessel function of the second kind of order $n$. Within the same approximation, the equilibrium number densities are~\cite{Buchmuller2005,DavidsonNardiNir2008}
\begin{equation}
 n_{N_k}^{\rm eq}=\frac{g_k M_k^2T}{2\pi^2}K_2(z_k),
 \qquad n_\ell^{\rm eq}=\frac{g_\ell T^3}{\pi^2},
 \label{eq:equilibrium_numbers}
\end{equation}
and the corresponding equilibrium energy density of $N_k$ is
\begin{equation}
 \rho_{N_k}^{\rm eq}=\frac{g_k M_k^2T^2}{2\pi^2}
 \left[3K_2(z_k)+z_kK_1(z_k)\right],
 \label{eq:equilibrium_energy}
\end{equation}
where $g_k=2$ for a Majorana RHN and $g_\ell=2$ for the lepton doublet. The first term on the right-hand side of Eq.~\eqref{eq:original_charge} describes the CP-violating source from out-of-equilibrium decays of $N_i$, while the second accounts for washout effects through inverse decays of $N_i$. Since both processes depend on the cosmological background through $H$ and $T$, Eqs.~\eqref{eq:original_rhoi} and~\eqref{eq:original_charge} are solved together with the background equations~\eqref{eq:original_rhod} and~\eqref{eq:original_rhor}.

When charged-lepton Yukawa interactions resolve individual flavors, the generation and washout of each flavor asymmetry must be treated separately. In the two-flavor regime, the tau direction is resolved, while the electron--muon direction (denoted by $\bot$) remains coherent. In the basis ($\bot$, $\tau$), the unflavored asymmetry equation~\eqref{eq:original_charge} generalizes to
\begin{equation}
 a\frac{d\bm n_\Delta}{da}+3\bm n_\Delta
 =-\frac{\langle\Gamma_i\rangle}{H}\left[
 \frac{\bm\varepsilon_i^{2\mathrm F}}{M_i}(\rho_{N_i}-\rho_{N_i}^{\rm eq})
 +\frac{n_{N_i}^{\rm eq}}{2n_\ell^{\rm eq}}
 \diag(\bm P_i^{2\mathrm F})\mathsf C_{2\mathrm F}\bm n_\Delta\right].
 \label{eq:physical_two_flavour}
\end{equation}
Here the flavor-dependent CP source is specified by $\varepsilon_{i\alpha}$ in Eq.~\eqref{eq:epsfl}, and the flavor projectors entering inverse-decay washout terms are
\begin{equation}
 P_{i\alpha}=\frac{|(Y_\nu)_{\alpha i}|^2}{(Y_\nu^\dagger Y_\nu)_{ii}}.
\end{equation}
Unlike the total CP asymmetry, the flavor asymmetries and projectors depend on the PMNS phases $\delta$ and $\sigma$ through the Yukawa columns in Eq.~\eqref{eq:aligned_yukawa_columns}. We further define $\Delta_\alpha=B/3-L_\alpha$ with number densities $n_{\Delta_\alpha}$, so that $n_{\Delta_\perp}=n_{\Delta_e}+n_{\Delta_\mu}$. The CP asymmetry, flavor projector and asymmetry-density vectors in Eq.~\eqref{eq:physical_two_flavour} are explicitly given by
\begin{equation}
 \bm\varepsilon_i^{2\mathrm F}=\begin{pmatrix}\varepsilon_{ie}+\varepsilon_{i\mu}\\\varepsilon_{i\tau}\end{pmatrix},\qquad
 \bm P_i^{2\mathrm F}=\begin{pmatrix}P_{ie}+P_{i\mu}\\P_{i\tau}\end{pmatrix},\qquad
 \bm n_\Delta=\begin{pmatrix}n_{\Delta_\perp}\\n_{\Delta_\tau}\end{pmatrix}.
 \label{eq:two_flavour_vectors}
\end{equation}
The spectator matrix $\mathsf C_{2\mathrm F}$ is taken from Ref.~\cite{Antusch2012},
\begin{equation}
 \mathsf C_{2\mathrm F}=\frac1{589}\begin{pmatrix}581&104\\194&614\end{pmatrix}.
 \label{eq:thermal_spectators}
\end{equation}
This matrix accounts for the redistribution of asymmetries by SM spectator processes, which conserve total $B-L$ but modify the lepton and Higgs asymmetries entering inverse decays of RHNs. Throughout this work, we adopt the standard spectator matrix under the corresponding chemical-equilibrium conditions~\cite{Nardi2006,Antusch2012}.

\subsubsection*{B. Boltzmann equations in comoving variables}
For convenience of numerical calculations, we reformulate the coupled Boltzmann equations in terms of dimensionless comoving variables. We normalize the scale factor to $a=1$ at
$T=T_0$, where $T_0=10^{16}\GeV$, and define
\begin{equation}
 x=\ln a,\qquad
 A_k=\frac{a^3\rho_{N_k}}{M_kT_0^3},\qquad
 Q_R=\frac{a^4\rho_R}{T_0^4},\qquad
 \Rrad=\frac{\pi^2g_*}{30}.
 \label{eq:comoving_definitions}
\end{equation}
By making use of $\frac{d}{dx}=a\frac{d}{da}=\frac{-1}{H}\frac{d}{dt}$, the background equations~\eqref{eq:original_rhod} and~\eqref{eq:original_rhor} can be rewritten as
\begin{align}
 \frac{dA_d}{dx}
 &=(3-F_d)A_d-\frac{\Gamma_d}{H}A_d,
 \label{eq:Ad}\\
 \frac{dQ_R}{dx}
 &=\frac{\Gamma_d}{H}\frac{aM_d}{T_0}A_d.
 \label{eq:QR}
\end{align}
With the definition of $u\equiv(Q_R/\Rrad)^{1/4}$, the temperature and the Hubble expansion rate follow from Eqs.~\eqref{eq:original_temperature} and~\eqref{eq:original_hubble} as
\begin{equation}
 T=T_0ue^{-x},\qquad
 H=\frac{T_0^2e^{-2x}}{\sqrt{3}M_P}
 \sqrt{Q_R+\frac{M_d}{T_0}e^xA_d}.
 \label{eq:bg}
\end{equation}
The relative contribution of the decoupled RHN to the cosmological background is characterized by the energy density ratio $r_d\equiv\rho_{N_d}/\rho_R$. An eMD epoch occurs when $N_d$ is nonrelativistic and $r_d>1$. For comparison, the standard RD background is recovered by setting $A_d=0$ and $Q_R=\Rrad$, yielding $H_{\RD}=\sqrt{\pi^2g_*/90}\,T^2/M_P$.

Having addressed the cosmological background, we now consider the evolution of the asymmetry-generating RHN $N_i$ and the $B-L$ asymmetry. The equilibrium comoving energy density of $N_k$, obtained from Eqs.~\eqref{eq:equilibrium_energy}, \eqref{eq:comoving_definitions} and~\eqref{eq:bg}, is given by
\begin{equation}
 A_k^{\rm eq}(z_k,u)=\frac{g_ku^3}{2\pi^2}
 \left[3z_kK_2(z_k)+z_k^2K_1(z_k)\right].
 \label{eq:comoving_equilibrium}
\end{equation}
With the introduction of the dimensionless comoving asymmetry $C_\Delta\equiv a^3n_\Delta/T_0^3$, the unflavored Boltzmann equations~\eqref{eq:original_rhoi} and~\eqref{eq:original_charge} become
\begin{align}
 \frac{dA_i}{dx}
 &=(3-F_i)A_i-J_i,
 \label{eq:comoving_generating}\\
 \frac{dC_\Delta}{dx}
 &=-\varepsilon_iJ_i-W_iC_\Delta.
 \label{eq:comoving_unflavoured}
\end{align}
Here $J_i=D_i(A_i-A_i^{\rm eq})$ describes the net contribution of $N_i$ decays and inverse decays. The dimensionless decay and washout coefficients are $D_i=\frac{\Gamma_i}{H}\frac{K_1(z_i)}{K_2(z_i)}$ and $W_i=\frac{\Gamma_i}{4H}z_i^2K_1(z_i)$, respectively. Both coefficients are sensitive to the cosmological expansion rate through their common dependence on $\Gamma_i/H$.

For the two-flavor regime, $C_\Delta$ is generalized to the comoving asymmetry vector $\bm C_\Delta\equiv a^3\bm n_\Delta/T_0^3$. The evolution of $A_i$ remains governed by Eq.~\eqref{eq:comoving_generating}, while Eq.~\eqref{eq:physical_two_flavour} is modified into the form
\begin{equation}
 \frac{d\bm C_\Delta}{dx}
 =-\bm\varepsilon_iJ_i
 -W_i\diag(\bm P_i)\mathsf C\bm C_\Delta.
 \label{eq:thermal}
\end{equation}
The quantities $J_i$, $D_i$ and $W_i$ retain their unflavoured expressions, while the flavor dependence enters through the CP asymmetries, the flavor projectors and the spectator matrix. To be concrete, these quantities are specified by Eqs.~\eqref{eq:two_flavour_vectors} and~\eqref{eq:thermal_spectators}, and the total comoving $B-L$ asymmetry is given by $C_\Delta=C_{\Delta_\perp}+C_{\Delta_\tau}$.

To obtain the leptogenesis results, we solve the background and leptogenesis equations together, assuming initial thermal abundances for both $N_d$ and $N_i$ and vanishing initial asymmetries. The initial conditions at $x=0$ are therefore $A_k(0)=A_k^{\rm eq}(M_k/T_0,1)$ for $k=d,i$, $Q_R(0)=\Rrad$ and $\bm C_\Delta(0)=0$. For the unflavored numerical calculations, we equivalently introduce an auxiliary variable $L$ satisfying $dL/dx=J_i-W_iL$ with $L(0)=0$, such that $C_\Delta=-\varepsilon_iL$.

After the generation of a $B-L$ asymmetry, electroweak sphaleron processes convert part of it into a baryon asymmetry. Then, the baryon-to-entropy ratio is given by~\cite{HarveyTurner1990}
\begin{equation}
 Y_B\equiv\frac{n_B}{s}
 =\frac{28}{79}\frac{n_{B-L}}{s}.
\end{equation}
With the entropy density $s=\frac{2\pi^2}{45}g_*T^3$, Eq.~\eqref{eq:bg} gives the comoving entropy $sa^3=T_0^3\mathcal S_0u^3$, where $\mathcal S_0\equiv\frac{2\pi^2}{45}g_*$. Since $u(0)=1$, the entropy enhancement relative to its initial value is $\Delta_S(x,0)=u(x)^3$. The final baryon asymmetry can thus be expressed as
\begin{equation}
 Y_B^{\rm f}\simeq\frac{28}{79}
 \frac{C_\Delta(x_f)}
 {\mathcal S_0\Delta_S(x_f,0)},
 \label{eq:yb}
\end{equation}
where $x_f$ denotes the epoch after the freeze-out of $B-L$-violating reactions and the completion of entropy injection from $N_d$ decays, when both the comoving $B-L$ asymmetry and the comoving entropy are conserved.

\section{Potential impacts of a highly decoupled RHN on leptogenesis}
\label{sec:cosmo_impacts}
A highly decoupled $N_d$ affects leptogenesis through three related mechanisms: entropy injection from its late decays dilutes the asymmetry yield, enhanced expansion rate in the eMD epoch modifies the generation and washout dynamics of lepton asymmetry from $N_i$ decays, and the same enhancement delays charged-lepton Yukawa equilibration which determines the flavor regimes for leptogenesis. Their relative importance depends on the timing of $N_d$ decay and matter dominated epoch with respect to asymmetry generation.

\subsection{Entropy dilution}
First of all, the decay of the long-lived $N_d$ injects energy into the radiation bath, increasing the comoving entropy and diluting any previously generated asymmetry~\cite{KingRoshanShow2026,DattaGhoshalSpaldingWhite2026,Zhang2026Nonthermal}. By virtue of $sa^3=T_0^3\Szero u^3$, the entropy enhancement between $x_a$ and $x_b$ can be obtained as
\begin{equation}
 \Delta_S(x_b,x_a)
 =\frac{s(x_b)a^3(x_b)}{s(x_a)a^3(x_a)}
 =\left[\frac{Q_R(x_b)}{Q_R(x_a)}\right]^{3/4}.
 \label{eq:dilution}
\end{equation}
Once $B-L$ violating reactions freeze out, the comoving $B-L$ asymmetry is conserved, and any subsequent entropy injection dilutes the previously generated asymmetry by a factor $\Delta_S^{-1}$.

\begin{figure}[!htbp]
\centering
\includegraphics[width=0.83\textwidth]{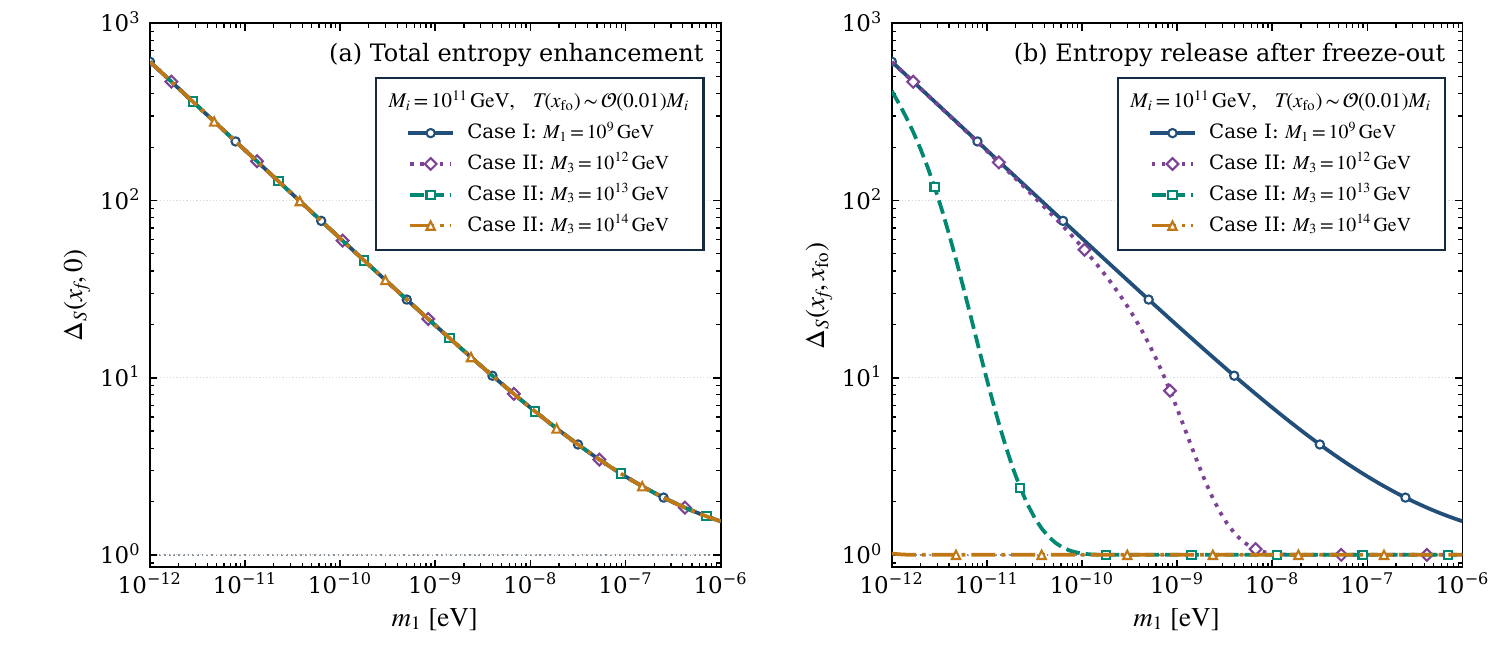}
\caption{Total entropy enhancement $\Delta_S(x_f,0)$ (a) and post-freeze-out entropy enhancement $\Delta_S(x_f,x_{\rm fo})$ (b) as functions of the lightest neutrino mass $m_1$ for Case I with $M_1=10^9\GeV$ and Case II with $M_3=10^{12},\,10^{13},\,10^{14}\GeV$. 
In all cases, we take $M_i=10^{11}\GeV$ and $T(x_{\rm fo})=0.01M_i$.}
\label{fig:rhn_entropy_dilution}
\end{figure}

The impact of entropy injection on leptogenesis depends on both the amount of entropy produced and the timing of its release relative to asymmetry generation. We therefore distinguish the total entropy enhancement $\Delta_S(x_f,0)$ from the post-freeze-out entropy enhancement $\Delta_S(x_f,x_{\rm fo})$, where $x_{\rm fo}$ denotes the freeze-out epoch of the asymmetry-generating reactions. For the purpose of this comparison, we take $T(x_{\rm fo})=0.01M_i$, corresponding to $z_i=100$. The two enhancement factors are shown in Figure~\ref{fig:rhn_entropy_dilution}.

As shown in Figure~\ref{fig:rhn_entropy_dilution}(a), the total entropy enhancement increases with decreasing $m_1$ and exhibits only a weak dependence on $M_d$. This behaviour can be understood by considering the duration of the eMD epoch, characterized by the temperature $T_{\rm dom}$ at which $N_d$ begins to dominate the energy density of the Universe and the reheating temperature $T_{\rm reh}$ at which its decay restores radiation domination. For a prolonged eMD epoch, the total entropy enhancement can be estimated in the instantaneous-decay approximation as $\Delta_S(x_f,0)\sim T_{\rm dom}/T_{\rm reh}$. For the adopted initial thermal abundance, one has $T_{\rm dom}\propto M_d$, while Eq.~\eqref{eq:widthd} implies $T_{\rm reh}\propto\sqrt{\Gamma_d M_P} \propto M_d\sqrt{m_1}$. Consequently, the dependence on $M_d$ approximately cancels, yielding
\begin{equation}
 \Delta_S(x_f,0)
 \sim\frac{T_{\rm dom}}{T_{\rm reh}}
 \propto m_1^{-1/2}.
 \label{eq:entropy_scaling}
\end{equation}
A smaller $m_1$ corresponds to a longer lifetime of $N_d$ and hence a more prolonged eMD epoch, resulting in greater entropy dilution. The scaling in Eq.~\eqref{eq:entropy_scaling} becomes less pronounced for shorter eMD epochs. This behaviour is qualitatively consistent with Ref.~\cite{DattaGhoshalSpaldingWhite2026}, where the entropy enhancement is estimated in the instantaneous-decay approximation. 
Nevertheless, to be more precise, our treatment has tracked the continuous evolution of the entropy throughout the decay of $N_d$.

Unlike the total entropy enhancement, the post-freeze-out entropy enhancement exhibits a pronounced dependence on $M_d$, as shown in Figure~\ref{fig:rhn_entropy_dilution}(b). For fixed $m_1$ and $M_i$, increasing $M_d$ raises $T_{\rm reh}$ and shifts entropy release to earlier times relative to asymmetry freeze-out. Similarly, increasing $m_1$ shortens the lifetime of $N_d$, reducing the fraction of entropy released after freeze-out. 
For example, for $m_1=10^{-12}\eV$, the total entropy enhancement is approximately $607$ for all four benchmarks, whereas the post-freeze-out enhancement factors are approximately $607$ in Case I and $606$, $415$ and $1.02$ in Case II for $M_3=10^{12},\,10^{13}$ and $10^{14}\GeV$, respectively.

In Case I, most of the entropy is released after asymmetry freeze-out over the displayed mass range, so that $\Delta_S(x_f,x_{\rm fo})\simeq\Delta_S(x_f,0)$. The dominant effect is therefore the dilution of the previously generated asymmetry. This can be easily understood by recalling that in Case I the decoupled RHN is $N_1$ (when it decays, the decay of $N_2$ has already finished much earlier). A similar behaviour occurs in Case II for $M_3=10^{12}\GeV$ at sufficiently small $m_1$. For larger $M_3$, however, the post-freeze-out entropy enhancement approaches unity at progressively smaller values of $m_1$, indicating that most of the entropy has already been released before freeze-out of $N_1$ decays. In this regime, entropy injection can overlap with asymmetry generation and modify the thermal history during leptogenesis. The final baryon asymmetry therefore cannot, in general, be inferred from the total entropy enhancement alone, since the modified expansion history also affects the dynamics of $N_1$ decays and inverse decays.

The same decay of $N_d$ that dilutes the asymmetry must also restore radiation domination before big-bang nucleosynthesis (BBN). This requirement sets a lower bound of a few MeV on the reheating temperature~\cite{Kawasaki2000}. We adopt $T_{\rm reh}\geq 5\,\mathrm{MeV}$ as an approximate BBN criterion. In estimating this bound, we use $g_*=10.75$, appropriate for the MeV temperature range, while retaining $g_*=106.75$ in the high-temperature leptogenesis calculations. Since $T_{\rm reh}\propto M_d\sqrt{m_1}$, the minimum allowed $M_d$ scales as $m_1^{-1/2}$. Thus, for smaller $m_1$, a larger $M_d$ is needed to compensate for the longer lifetime of $N_d$.

\begin{figure}[htbp]
\centering
\includegraphics[width=0.78\textwidth]{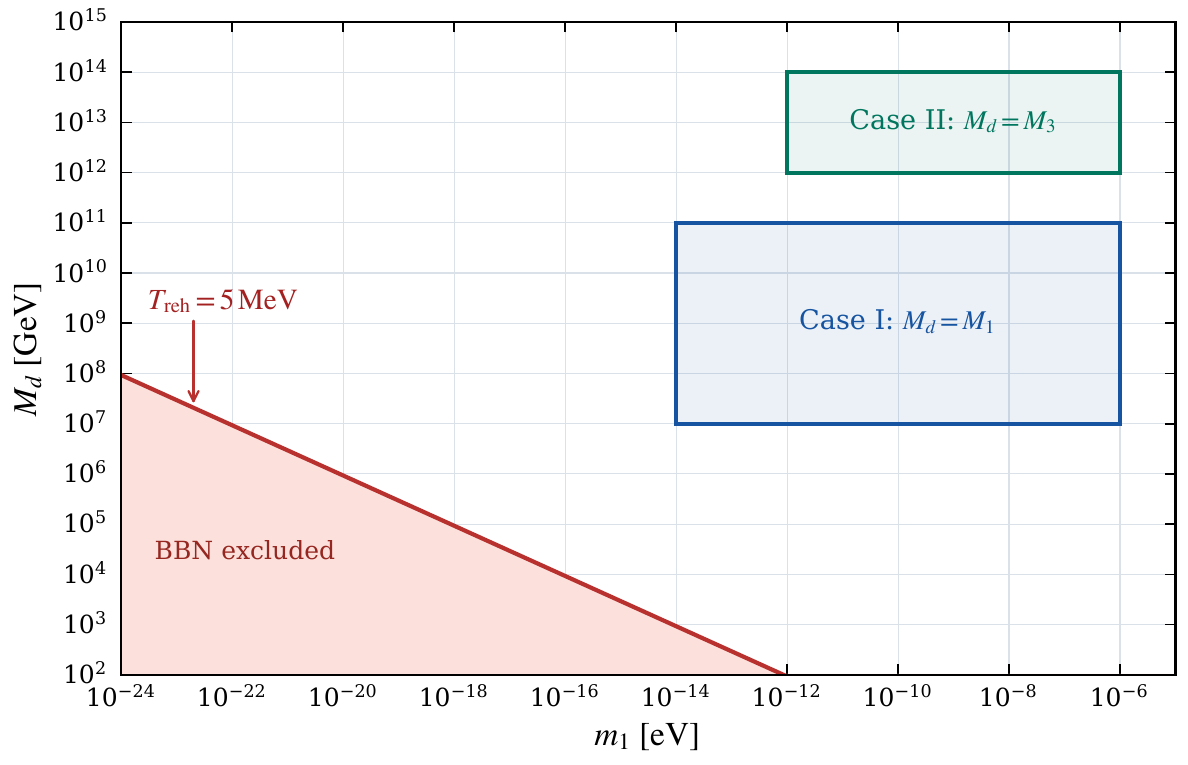}
\caption{Approximate BBN constraint on the $(m_1,M_d)$ plane. The red line corresponds to $T_{\rm reh}=5\,\mathrm{MeV}$, estimated from $\Gamma_d=H_{\RD}(T_{\rm reh})$ with $g_*=10.75$ at this temperature. The red shading indicates the region excluded by this criterion. The blue and green rectangles show the combined mass ranges scanned in Case I ($M_d=M_1$) and Case II ($M_d=M_3$), respectively.}
\label{fig:bbn_constraints}
\end{figure}

As shown in Figure~\ref{fig:bbn_constraints}, the BBN criterion excludes the lower-left region of the $(m_1,M_d)$ plane, where $N_d$ decays too late. Both the Case I and Case II scan regions in the following numerical calculations lie well above the exclusion boundary, even at their lower-left corners where reheating occurs at the lowest temperature. The BBN bound therefore places no realistic restriction on the parameter space explored in either case for leptogenesis from RHN decays.

\subsection{Modified decay and washout dynamics}
In addition to entropy dilution, the energy density of the decoupled RHN enhances the Hubble expansion rate and thereby modifies the dynamics of asymmetry generation and washout. At a given radiation temperature, the enhancement of the Hubble expansion rate relative to the standard RD background can be expressed as
\begin{equation}
 \mathcal H_d(T)\equiv
 \frac{H(T)}{H_{\RD}(T)}
 =\sqrt{1+r_d(T)},
 \label{eq:expansion_enhancement}
\end{equation}
where $r_d=\rho_{N_d}/\rho_R$ is the energy density ratio defined in Sec.~\ref{sec:kinetic_framework}.

As discussed in Sec.~\ref{sec:kinetic_framework}, both the dimensionless decay and washout coefficients depend on the ratio $\Gamma_i/H$. Although the microscopic reaction rates remain unchanged at a given temperature, the enhanced Hubble expansion rate reduces the effectiveness of both $N_i$ decays and inverse decays relative to the expansion of the Universe. For identical parameters, the decay and washout coefficients in Eq.~\eqref{eq:thermal} are therefore modified by a common suppression factor,
\begin{equation}
 D_i^{\eMD}(T)=\frac{D_i^{\RD}(T)}{\mathcal H_d(T)}, \qquad W_i^{\eMD}(T)=\frac{W_i^{\RD}(T)}{\mathcal H_d(T)}.
 \label{eq:decay_washout_suppression}
\end{equation}
To characterize the strength of these interactions relative to the expansion rate at the leptogenesis scale, we introduce the effective decay parameter
\begin{equation}
 K_i^{\eMD}\equiv
 \left.\frac{\Gamma_i}{H}\right|_{T=M_i}
 =\frac{K_i^{\RD}}{\sqrt{1+r_d(M_i)}},
 \label{eq:general_decay_parameter}
\end{equation}
where $K_i^{\RD}=\left.\Gamma_i/H_{\RD}\right|_{T=M_i} =\widetilde m_i/m_*$ and $m_*=\sqrt{\pi^2g_*/90}\,4\pi v^2/M_P\sim0.001$ eV. Unlike its RD counterpart, the effective decay parameter depends explicitly on the cosmological background modified by the decoupled RHN.

\begin{figure}[!htbp]
\centering
\includegraphics[width=0.97\textwidth]
{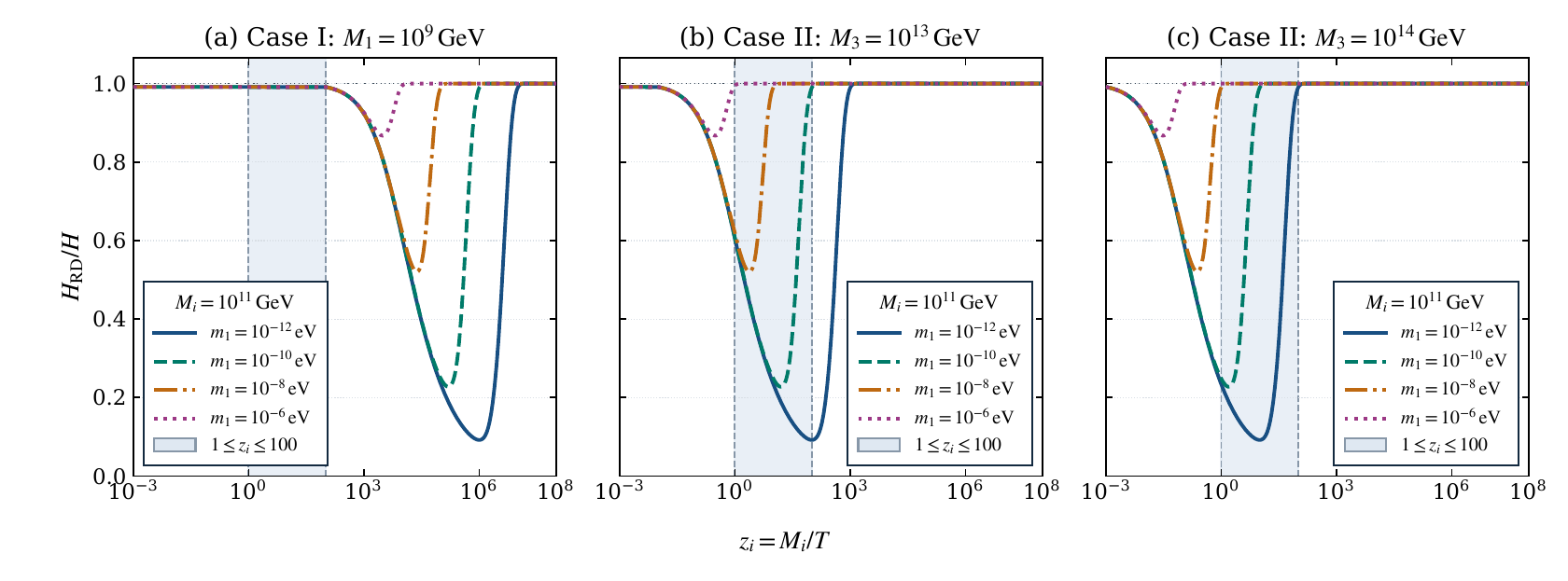}
\caption{Evolution of the common suppression factor $\mathcal H_d^{-1}=H_{\RD}/H$ of the dimensionless decay and washout coefficients [Eq.~\eqref{eq:decay_washout_suppression}] as a function of $z_i=M_i/T$ for $M_i=10^{11}\GeV$ and the indicated values of $m_1$. Panel (a) corresponds to Case I with $M_1=10^9\GeV$, while panels (b) and (c) correspond to Case II with $M_3=10^{13}\GeV$ and $10^{14}\GeV$, respectively. The shaded region denotes $1\leq z_i\leq100$.}
\label{fig:rhn_decay_washout_suppression}
\end{figure}

The impact of the enhanced expansion rate on leptogenesis depends on both the magnitude of the suppression and its timing relative to asymmetry generation. Figure~\ref{fig:rhn_decay_washout_suppression} shows the evolution of the common suppression factor $\mathcal H_d^{-1}$ as a function of $z_i=M_i/T$. The shaded region, $1\leq z_i\leq100$, represents the characteristic interval of asymmetry generation.

The characteristic behaviour of the suppression factor can be understood from the evolution of $r_d$. Once $N_d$ becomes nonrelativistic, its energy density decreases as $a^{-3}$, whereas the radiation energy density decreases as $a^{-4}$ in the absence of significant entropy injection. Consequently, $r_d\propto a$ and $\mathcal H_d^{-1}$ decreases as the Universe expands. When $N_d$ decays, its energy density is depleted and transferred to the radiation bath, causing $\mathcal H_d^{-1}$ to approach unity as radiation domination is restored. For fixed $M_d$, a larger $m_1$ increases $\Gamma_d$ according to Eq.~\eqref{eq:widthd}, shortening the lifetime of $N_d$ and reducing the maximum enhancement of the expansion rate.

For Case I, Figure~\ref{fig:rhn_decay_washout_suppression}(a) shows that $\mathcal H_1^{-1}$ remains close to unity throughout $1\leq z_i\leq100$ for all four values of $m_1$. Owing to the hierarchy $M_1\ll M_2$ for the chosen benchmark, the energy density of $N_1$ becomes significant only after the asymmetry generated by $N_2$ has frozen out. The decay and washout dynamics of $N_2$ are therefore approximately those of the standard RD background, and the dominant effect of $N_1$ is the subsequent entropy dilution, consistent with Figure~\ref{fig:rhn_entropy_dilution}(b).

For Case II, the heavier $N_3$ becomes nonrelativistic at a much higher temperature, allowing the enhanced expansion period to overlap with asymmetry generation driven by $N_1$. As shown in Figure~\ref{fig:rhn_decay_washout_suppression}(b) and (c), for $m_1=10^{-12}\eV$, the values of $\mathcal H_3^{-1}$ at $z_i=1$ and $100$ are approximately $(0.61,0.09)$ for $M_3=10^{13}\GeV$ and $(0.23,0.99)$ for $M_3=10^{14}\GeV$, respectively. Although the minimum value of $\mathcal H_3^{-1}$ is approximately $0.09$ in both cases, increasing $M_3$ by an order of magnitude shifts the minimum from $z_i\simeq100$ to $z_i\simeq10$. This behaviour follows from the approximate scalings $T_{\rm dom}\propto M_3$ and $T_{\rm reh}\propto M_3\sqrt{m_1}$ discussed above. For fixed $m_1$, increasing $M_3$ shifts both the onset and the end of the eMD epoch towards higher temperatures, while leaving their ratio approximately unchanged.

The simultaneous suppression of decays and washout has competing effects on the final baryon asymmetry. Weaker washout is favorable to the survival of the generated asymmetry, whereas the suppression of $D_i$ directly affects the evolution of the RHN abundance and hence the CP-violating source through the term $J_i=D_i(A_i-A_i^{\rm eq})$. Moreover, for leptogenesis mechanisms that rely on differential washout for different flavors, an excessive suppression of inverse decays can reduce the differences among different flavor efficiencies and hence the net asymmetry.

The enhanced expansion rate also affects the equilibration of charged-lepton Yukawa interactions, thereby modifying the flavor regimes relevant for leptogenesis, as discussed below.

\subsection{Shifts of flavor-regime boundaries}
The enhanced Hubble expansion rate also affects the equilibration of charged-lepton Yukawa interactions, thereby shifting the flavor regimes relevant for leptogenesis~\cite{RoshanShow2026,KingRoshanShow2026,Dev2018}. The equilibration of each charged-lepton flavor is governed by the competition between its thermally averaged Yukawa interaction rate and the Hubble expansion rate. The former is measured by $\langle\Gamma_\alpha\rangle=c_\alpha y_\alpha^2T$, where $y_\alpha=\sqrt{2}m_\alpha/v$ and
$c_\alpha=5\times10^{-3}$. With the help of Eq.~\eqref{eq:expansion_enhancement}, one obtains
\begin{equation}
 \mathcal R_\alpha(T)
 \equiv\frac{\langle\Gamma_\alpha\rangle}{H(T)},
 \qquad
 \mathcal R_\alpha^{\eMD}(T)
 =\frac{\mathcal R_\alpha^{\RD}(T)}{\mathcal H_d(T)}
 =\frac{T_{\alpha,\RD}^*}{T\mathcal H_d(T)}.
 \label{eq:flavour_rates}
\end{equation}
Here $T_{\alpha,\RD}^*=c_\alpha y_\alpha^2M_P/\sqrt{\Rrad/3}$ is the equilibration temperature of flavor $\alpha$ in the standard RD background.

Since $\mathcal H_d(T)\geq1$, the enhanced expansion rate suppresses $\mathcal R_\alpha$ at a given temperature, delaying the equilibration of the corresponding Yukawa interaction. The modified equilibration temperature $T_\alpha^*$ is determined by the condition $\mathcal R_\alpha^{\eMD}(T_\alpha^*)=1$, which gives
\begin{equation}
 T_\alpha^*\sqrt{1+r_d(T_\alpha^*)}=T_{\alpha,\RD}^*.
 \label{eq:flavour_threshold}
\end{equation}
This relation directly connects the shift in the equilibration temperature to the relative energy density of the decoupled RHN. During a prolonged period of matter domination, before significant entropy injection from $N_d$ decays, the energy densities scale as $\rho_{N_d}\propto a^{-3}$ and $\rho_R\propto a^{-4}$. Consequently, one has $r_d\simeq T_{\rm dom}/T$, and in the limit $r_d\gg1$, Eq.~\eqref{eq:flavour_threshold} reduces to $T_\alpha^*\simeq(T_{\alpha,\RD}^*)^2/T_{\rm dom}$. When entropy injection becomes significant, this approximation breaks down, and the equilibration temperatures are determined from the full background evolution.

To investigate how these shifts affect leptogenesis, we adopt a fixed-flavor approximation in which the flavor regime is determined at $T=M_i$ according to
\begin{equation}
 \mathcal F=
 \begin{cases}
  1\mathrm F,&\mathcal R_\tau<1,\\
  2\mathrm F,&\mathcal R_\tau\geq1,\ \mathcal R_\mu<1,\\
  3\mathrm F,&\mathcal R_\mu\geq1.
 \end{cases}
 \label{eq:flavour}
\end{equation}
In this approximation, the two-flavor regime corresponds to $T_\mu^*<M_i\leq T_\tau^*$. A delay in muon Yukawa equilibration lowers the lower boundary of this regime, allowing two-flavor leptogenesis to operate at smaller RHN masses. Conversely, a delay in tau Yukawa equilibration lowers its upper boundary, shifting part of the original two-flavor domain into the unflavored regime. The extent of the two-flavor regime therefore depends on the relative shifts of these two equilibration temperatures.

\begin{figure}[!htbp]
\centering
\includegraphics[width=0.89\textwidth]{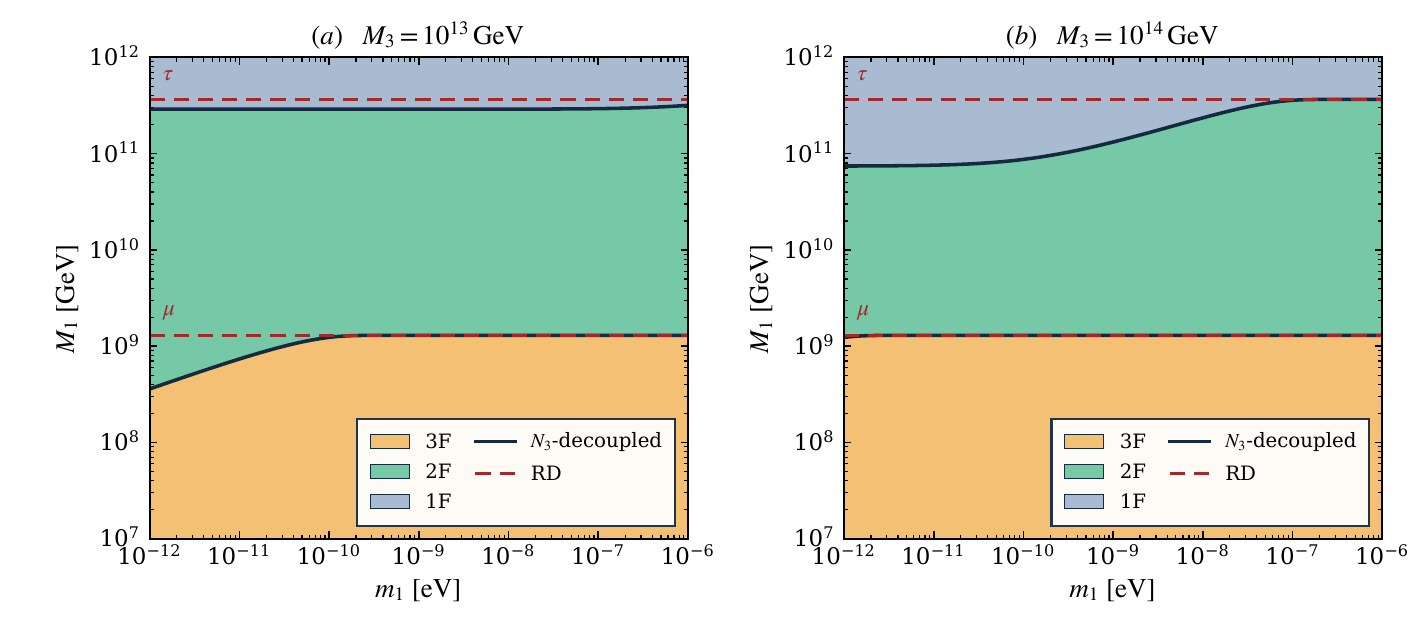}
\caption{Flavour regimes on the $(m_1,M_1)$ plane for Case II with $M_3=10^{13}\GeV$ (left) and $M_3=10^{14}\GeV$ (right). The solid curves indicate the modified flavor-regime boundaries determined by $\mathcal R_\alpha(T=M_1)=1$ ($\alpha=\mu,\tau$), while the red dashed lines indicate the corresponding boundaries in the standard RD background. The coloured regions represent the flavour regimes defined in Eq.~\eqref{eq:flavour}.}
\label{fig:n3_flavour_regimes}
\end{figure}

Figure~\ref{fig:n3_flavour_regimes} illustrates these effects in Case II, where the highly decoupled $N_3$ modifies the cosmological background during $N_1$ leptogenesis. For example, for $m_1=10^{-12}\eV$ and $M_3=10^{13}\GeV$, the muon Yukawa equilibration temperature decreases from approximately $1.2\times10^9\GeV$ in the RD background to $3.6\times10^8\GeV$, extending the two-flavor regime towards lower values of $M_1$. For $M_3=10^{14}\GeV$, the tau Yukawa equilibration temperature decreases from approximately $3.6\times10^{11}\GeV$ to $7.4\times10^{10}\GeV$, substantially reducing the upper boundary of the two-flavor regime.

The different behaviour of the two benchmarks reflects the timing of the eMD epoch relative to charged-lepton Yukawa equilibration. For fixed $m_1$, increasing $M_3$ shifts the eMD epoch towards higher temperatures, enhancing its impact on tau Yukawa equilibration while allowing RD to be restored before muon Yukawa equilibration. For fixed $M_3$, increasing $m_1$ shortens the lifetime of $N_3$, leading to an earlier restoration of RD and reducing the shifts in the flavor-regime boundaries.

The shifts of flavor-regime boundaries is particularly relevant for leptogenesis mechanisms that crucially rely on flavor effects, since it can determine whether the flavor structure required for successful leptogenesis is realized. Together, entropy dilution, modified decay and washout dynamics, and flavor-regime boundaries determine the viability and parameter constraints of the leptogenesis mechanisms investigated in Secs.~\ref{sec:decoupled_n1} and~\ref{sec:decoupled_n3}.

\section{Leptogenesis with a highly decoupled $N_1$}
\label{sec:decoupled_n1}
We first consider Case I, in which the lightest RHN $N_1$ is highly decoupled. Following the index assignment in Table~\ref{tab:cases}, we take $(d,i,j)=(1,2,3)$. 
In this scenario, the $B-L$ asymmetry is generated by the out-of-equilibrium decays of $N_2$, with $N_3$ contributing to the decay CP asymmetries through loop corrections. For concreteness, we fix the mass ratio $r_M=M_3/M_2=10$. (In fact, For hierarchical $M_3$ and $M_2$, the results are largely insensitive to the precise value of the mass ratio $M_3/M_2$). The long-lived $N_1$ can subsequently dominate the energy density of the Universe and dilute the previously generated asymmetry through its decay.

\begin{figure}[htbp]
\centering
\includegraphics[width=0.9\textwidth]{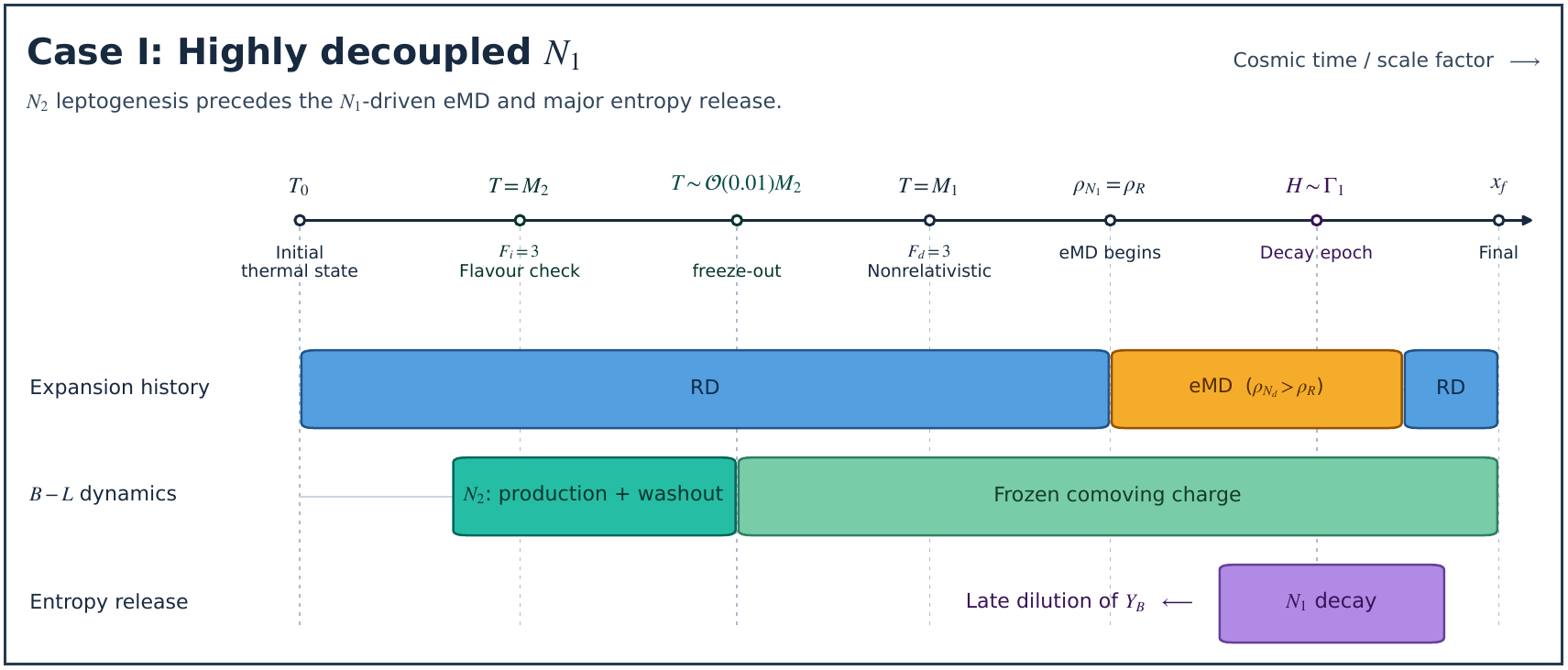}
\caption{Schematic cosmological history of Case I with a highly decoupled $N_1$. In the illustrated scenario, $N_2$ decays generate the $B-L$ asymmetry during RD, before the onset of the $N_1$-induced eMD epoch. Subsequent entropy injection from $N_1$ decays dilutes $Y_B$ while leaving the frozen comoving $B-L$ asymmetry unchanged. The flavor regime is determined at $T=M_2$ according to Eq.~\eqref{eq:flavour}, and $T(x_{\rm fo})\sim\mathcal{O}(0.01)M_2$ denotes freeze-out cutoff, where $x_{\rm fo}$ is the corresponding value of $x=\ln a$. The illustrated ordering of events assumes $M_1<T(x_{\rm fo})$.}
\label{fig:n1_schematic}
\end{figure}

Figure~\ref{fig:n1_schematic} illustrates a representative cosmological history in which asymmetry generation and entropy injection are well separated. The $B-L$ asymmetry is generated during RD and freezes out before the onset of the $N_1$-induced eMD epoch. The subsequent decay of $N_1$ increases the comoving entropy and dilutes the previously generated asymmetry while leaving the frozen comoving $B-L$ asymmetry unchanged.

The relative importance of the three physical effects discussed in Sec.~\ref{sec:cosmo_impacts} can be understood from this separation of the two epochs. As shown in Figure~\ref{fig:rhn_decay_washout_suppression}, the suppression factor $H_{\RD}/H$ remains close to unity throughout the relevant period of $N_2$ decays and washout for the Case I benchmark. Consequently, both the decay and washout efficiencies and the flavor regime relevant for leptogenesis remain approximately those of the standard RD background. Meanwhile, Figure~\ref{fig:rhn_entropy_dilution} shows that almost all of the entropy enhancement occurs after asymmetry freeze-out. 
In this regime, late entropy dilution therefore constitutes the dominant cosmological effect on leptogenesis.

This separation allows us to derive an approximate scaling relation for the final baryon asymmetry. We first consider the RHN-mass dependence of the CP asymmetries. For fixed $r_M$, CI and PMNS parameters, Eq.~\eqref{eq:epsfl} implies
\begin{equation}
 \varepsilon_{2\alpha}\propto M_2.
\end{equation}
The same scaling holds for the total CP asymmetry $\varepsilon_2$ provided it is nonzero.

The RHN-mass dependence of the decay and washout efficiencies can be understood from the corresponding coefficients $D_2$ and $W_2$. During RD, both the decay width $\Gamma_2$ and the Hubble expansion rate $H_{\RD}$ scale as $M_2^2$ for fixed $z_2=M_2/T$ and fixed $\widetilde m_2$. Their ratio is therefore independent of $M_2$. Since $\mathcal H_d^{-1}\simeq1$ during asymmetry generation and washout, the corresponding efficiencies remain approximately independent of the overall RHN-mass scale within a given flavor regime.

Finally, since most of the entropy is released after asymmetry freeze-out, the post-freeze-out entropy enhancement satisfies 
$\Delta_S(x_f,x_{\rm fo})\simeq\Delta_S(x_f,0)$, as illustrated in Figure~\ref{fig:rhn_entropy_dilution}(b). 
For a prolonged eMD epoch, Eq.~\eqref{eq:entropy_scaling} then gives $\Delta_S(x_f,0)\propto m_1^{-1/2}$, with only a weak dependence on $M_1$.

Combining these results with Eq.~\eqref{eq:yb}, we find that the dependence of the final baryon asymmetry on the RHN masses and $m_1$ approximately factorizes from its dependence on the CP parameters. In particular, in the two-flavor regime, we obtain
\begin{equation}
 Y_B^{\rm f}\simeq M_2\sqrt{m_1}\,
 \mathcal G_{2\mathrm F}^{\rm I}(a_R,b_R,\delta,\sigma),
 \label{eq:mass_scaling_2F}
\end{equation}
where $\mathcal G_{2\mathrm F}^{\rm I}$ encodes the dependence of the flavor-dependent CP asymmetries and washout efficiencies on the CI parameters and PMNS phases.
This approximate factorization implies that the CP parameters maximizing the final baryon asymmetry are largely insensitive to variations in the RHN masses and $m_1$.

It follows that the minimum mass of $N_2$ required to reproduce the observed baryon asymmetry satisfies
\begin{equation}
 M_{2,\min}\propto m_1^{-1/2},
 \label{eq:minimum_mass_scaling}
\end{equation}
with only a weak dependence on $M_1$. This scaling holds provided that asymmetry generation and entropy injection are well separated. The same argument also applies to unflavored leptogenesis when the total decay CP asymmetry $\varepsilon_2$ is nonzero.

\subsection{Unflavored leptogenesis}
We begin with unflavored leptogenesis, which provides a reference for assessing the impact of entropy dilution on leptogenesis before considering flavor-dependent mechanisms.
To determine the minimum asymmetry-generating RHN mass required for successful leptogenesis, we adopt a common numerical procedure for the mass-plane analyses throughout this work. For each pair $(m_1,M_d)$, we first determine the cosmological background by solving the coupled background equations. 
For each trial value of $M_i$, the flavor regime is then determined at $T=M_i$ according to Eq.~\eqref{eq:flavour}. Within the corresponding flavor regime, we maximize the final baryon asymmetry over the allowed CI parameters and, where relevant, the PMNS phases. The minimum asymmetry-generating RHN mass is defined as
\begin{equation}
 \begin{aligned}
 M_{i,\min}^{\mathcal B}(m_1,M_d)
 &=\inf\Bigl\{M_i:\ \max_{\boldsymbol\xi\in\mathcal B}
 Y_B^{\rm f}(m_1,M_d,M_i;\boldsymbol\xi)
 \geq Y_B^{\rm obs}\Bigr\},
 \end{aligned}
 \label{eq:scan_minimum}
\end{equation}
where $\mathcal B$ specifies the CP-parameter branch and the flavor prescription, and $\boldsymbol\xi$ denotes the corresponding set of CP parameters.

For Case I under consideration, Eq.~\eqref{eq:scan_minimum} helps us determine $M_{2,\min}^{\mathcal B}(m_1,M_1)$. In the unflavored regime, the total decay CP asymmetry is independent of the PMNS phases. We therefore optimize only the real and imaginary parts $(a_R,b_R)$ of the complex CI angle $\theta_R$, with $|b_R|\leq3$. 
Note that large values of $|b_R|$ require increasingly fine-tuned cancellations among the individual seesaw contributions to reproduce the observed light neutrino masses. Motivated by the naturalness considerations of Ref.~\cite{BlanchetDiBari2009}, we restrict the scan to $|\sinh b_R|\lesssim 10$, corresponding approximately to $|b_R|\leq 3$.

\begin{figure}[htbp]
\centering
\includegraphics[width=0.59\textwidth]{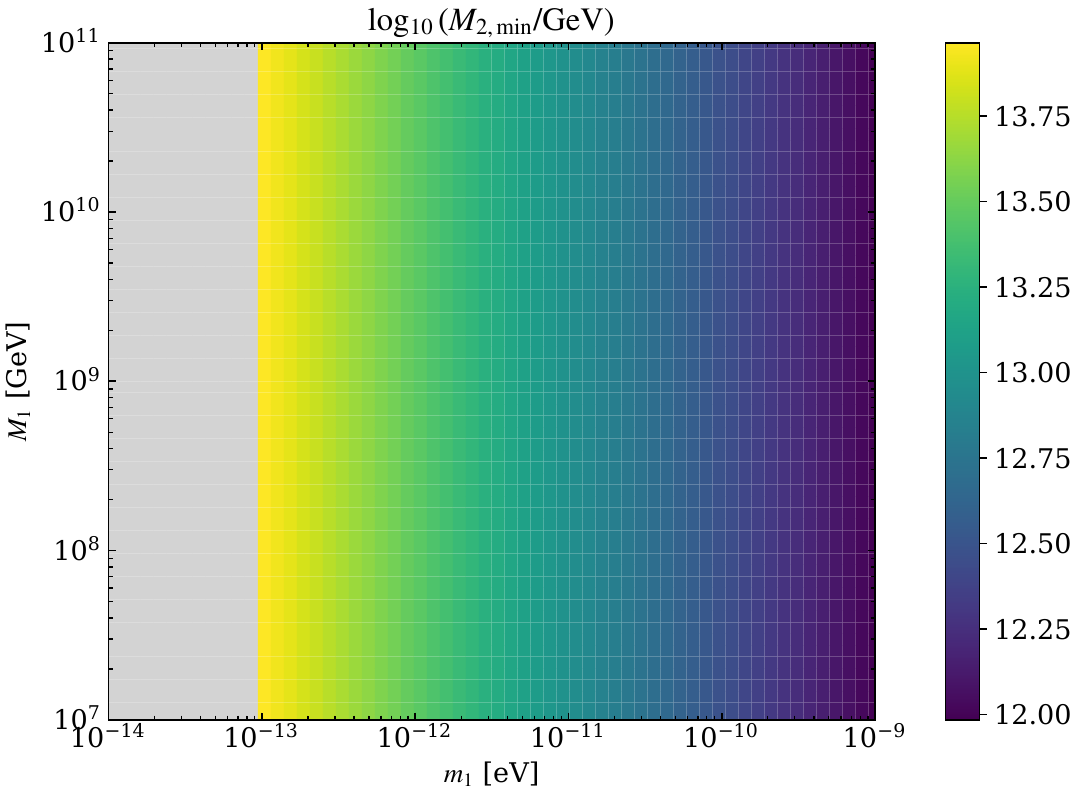}
\caption{Minimum $N_2$ mass $M_{2,\min}$ required for successful unflavored leptogenesis on the $(m_1,M_1)$ plane in Case I, with a highly decoupled $N_1$ and $M_3=10M_2$. Grey regions indicate that no solution reproducing the observed baryon asymmetry $Y_B^{\rm obs}$ was found.}
\label{fig:n1_1f}
\end{figure}

In all the following mass-plane figures, grey regions indicate parameter regions in which the observed baryon asymmetry cannot be reproduced within the adopted mass and CP-parameter ranges and the corresponding flavor prescription. 
Figure~\ref{fig:n1_1f} shows the minimum $N_2$ mass $M_{2,\min}$ required for successful unflavored leptogenesis on the $(m_1,M_1)$ plane, for $10^{-14}\leq m_1/\mathrm{eV}\leq10^{-9}$ and $10^7\leq M_1/\mathrm{GeV}\leq10^{11}$. The nearly vertical colour bands indicate that $M_{2,\min}$ depends predominantly on $m_1$ and only weakly on $M_1$.

This behaviour can be understood from the dependence of entropy dilution on the lightest light-neutrino mass. As $m_1$ decreases, the lifetime of $N_1$ increases, leading to a longer eMD epoch and a larger entropy enhancement, as shown in Figure~\ref{fig:rhn_entropy_dilution}(a). A larger previously generated $B-L$ asymmetry is therefore required to compensate for the subsequent dilution. Since the total decay CP asymmetry scales linearly with $M_2$, successful leptogenesis requires a larger $M_2$ at smaller $m_1$.

Quantitatively, $M_{2,\min}$ decreases from approximately $10^{14}\GeV$ at $m_1\sim10^{-13}\eV$ to $10^{12}\GeV$ at $m_1\sim10^{-9}\eV$, in agreement with the approximate scaling $M_{2,\min}\propto m_1^{-1/2}$ derived in Eq.~\eqref{eq:minimum_mass_scaling}. We adopt an upper limit of $M_2=10^{14}\GeV$ in our scan, since at higher masses, RHN-mediated $\Delta L=2$ scattering processes can become sufficiently efficient to strongly wash out the lepton asymmetry generated by $N_2$
decays~\cite{Giudice2004}. At sufficiently small $m_1$, entropy dilution becomes so strong that the required $M_2$ exceeds this upper limit, giving rise to the nearly vertical boundary of the grey region.

These results demonstrate that late entropy dilution can substantially increase the RHN mass required for successful leptogenesis relative to the conventional scenario~\cite{DavidsonIbarra2002}. The unflavored results thus provide a useful reference for investigating how the additional requirements of flavor-dependent CP asymmetries and differential washout affect the viability of leptogenesis.

\subsection{Purely flavored leptogenesis}
\label{sec:pure_case1}
In the unflavored regime, successful leptogenesis requires a nonvanishing total decay CP asymmetry. Once the tau Yukawa interaction enters equilibrium, however,
the tau flavour is resolved from the coherent electron--muon direction, allowing the two flavor asymmetries to undergo different washout. 
Consequently, a net $B-L$ asymmetry can be generated even when the total decay CP asymmetry vanishes. This mechanism is commonly referred to as purely flavored leptogenesis~\cite{Nardi2006,Pascoli2007,MolinaroPetcov2009}.

We focus on the strictly purely flavored limit, $\varepsilon_i=\sum_\alpha\varepsilon_{i\alpha}=0$ with $\bm\varepsilon_i\ne\bm 0$. Within the Yukawa structures considered in this work, this condition can be realized through two distinct CI branches, corresponding to a real CI angle $\theta_R=a_R$ (with $b_R=0$) and a purely imaginary CI angle $\theta_R=ib_R$ (with $a_R=0$). With the common index convention introduced in Sec.~\ref{sec:framework}, the corresponding off-diagonal elements of $Y_\nu^\dagger Y_\nu$ are obtained as
\begin{align}
 \left.(Y_\nu^\dagger Y_\nu)_{ij}\right|_{\theta_R=a_R}
 &=\frac{2\sqrt{M_iM_j}}{v^2}
 (m_3-m_2)\cos a_R\sin a_R,\\
 \left.(Y_\nu^\dagger Y_\nu)_{ij}\right|_{\theta_R=ib_R}
 &=-i\frac{2\sqrt{M_iM_j}}{v^2}
 (m_2+m_3)\cosh b_R\sinh b_R.
\end{align}
We see that the off-diagonal element is purely real in the first branch and purely imaginary in the second. Both branches therefore satisfy $\operatorname{Im}\bigl[(Y_\nu^\dagger Y_\nu)_{ij}^{\,2}\bigr]=0$, ensuring that the total decay CP asymmetry vanishes.

The individual flavor-dependent CP asymmetries, however, can remain nonzero. Substituting the above expressions into Eq.~\eqref{eq:epsfl} yields
\begin{equation}
 \varepsilon_{i\alpha}^{\rm Re,Im}
 =\frac{\operatorname{Im}\bigl[
 (Y_\nu^*)_{\alpha i}(Y_\nu)_{\alpha j}
 (Y_\nu^\dagger Y_\nu)_{ij}\bigr]}
 {8\pi(Y_\nu^\dagger Y_\nu)_{ii}}
 \times
 \begin{cases}
 f(r_{ji})+g(r_{ji}),&\theta_R=a_R,\\
 f(r_{ji})-g(r_{ji}),&\theta_R=ib_R.
 \end{cases}
 \label{eq:pure_branches}
\end{equation}
The different combinations of loop functions arise from the relative sign between $(Y_\nu^\dagger Y_\nu)_{ij}$ and $(Y_\nu^\dagger Y_\nu)_{ji}$ in the two branches. In both cases, the vanishing total CP asymmetry implies $\varepsilon_{i\perp}=-\varepsilon_{i\tau}$ in the two-flavor regime.

To illustrate how these equal and opposite CP asymmetries can generate a net $B-L$ asymmetry, we temporarily neglect spectator effects by setting $\mathsf C_{2\mathrm F}$ equal to the identity matrix in Eq.~\eqref{eq:thermal}. For vanishing initial asymmetries, the formal solution for the total comoving $B-L$ asymmetry is
\begin{align}
 C_\Delta(x_f)
 &=-\varepsilon_{i\tau}
 \bigl(L_\tau-L_\perp\bigr),
 \label{eq:flavour_charge}\\
 L_\alpha
 &=\int_0^{x_f}J_i(x)
 \exp\!\left[-P_{i\alpha}
 \int_x^{x_f}W_i(x')\,dx'\right]dx,
 \qquad \alpha=\perp,\tau.
 \label{eq:flavour_efficiency}
\end{align}
Here $L_\alpha$ characterises the efficiency with which the asymmetry generated in flavor $\alpha$ survives inverse-decay washout. For equal flavor efficiencies, the two contributions cancel exactly. Different flavor projectors, however, can lead to unequal washout strengths and hence to 
$L_\tau\ne L_\perp$, allowing a net $B-L$ asymmetry to survive. Eq.~\eqref{eq:flavour_charge} thus makes explicit the interplay between flavor-dependent CP asymmetries and differential washout. In the numerical analysis to be more precise,  we retain the full spectator matrix given in Eq.~\eqref{eq:thermal_spectators}.

We now investigate whether this mechanism can reproduce the observed baryon asymmetry in the presence of entropy dilution from $N_1$ decays. 
For each pair $(m_1,M_1)$, we restrict the analysis to the flavored regime, requiring $\mathcal R_\tau\geq1$ at $T=M_2$, 
in accordance with Eq.~\eqref{eq:flavour}. The lepton asymmetry yield in the two CI branches are optimized independently over $(a_R,\delta,\sigma)$ and $(b_R,\delta,\sigma)$, respectively, with $a_R\in[0,\pi]$, $b_R\in[-3,3]$ and $\delta,\sigma\in[0,2\pi]$. The neutrino mixing angles are fixed to the values specified in Sec.~\ref{sec:yukawa}. For each branch, the minimum $N_2$ mass $M_{2,\min}$ required to reproduce $Y_B^{\rm obs}$ is determined following Eq.~\eqref{eq:scan_minimum}.

\begin{figure}[htbp]
\centering
\includegraphics[width=0.93\textwidth] {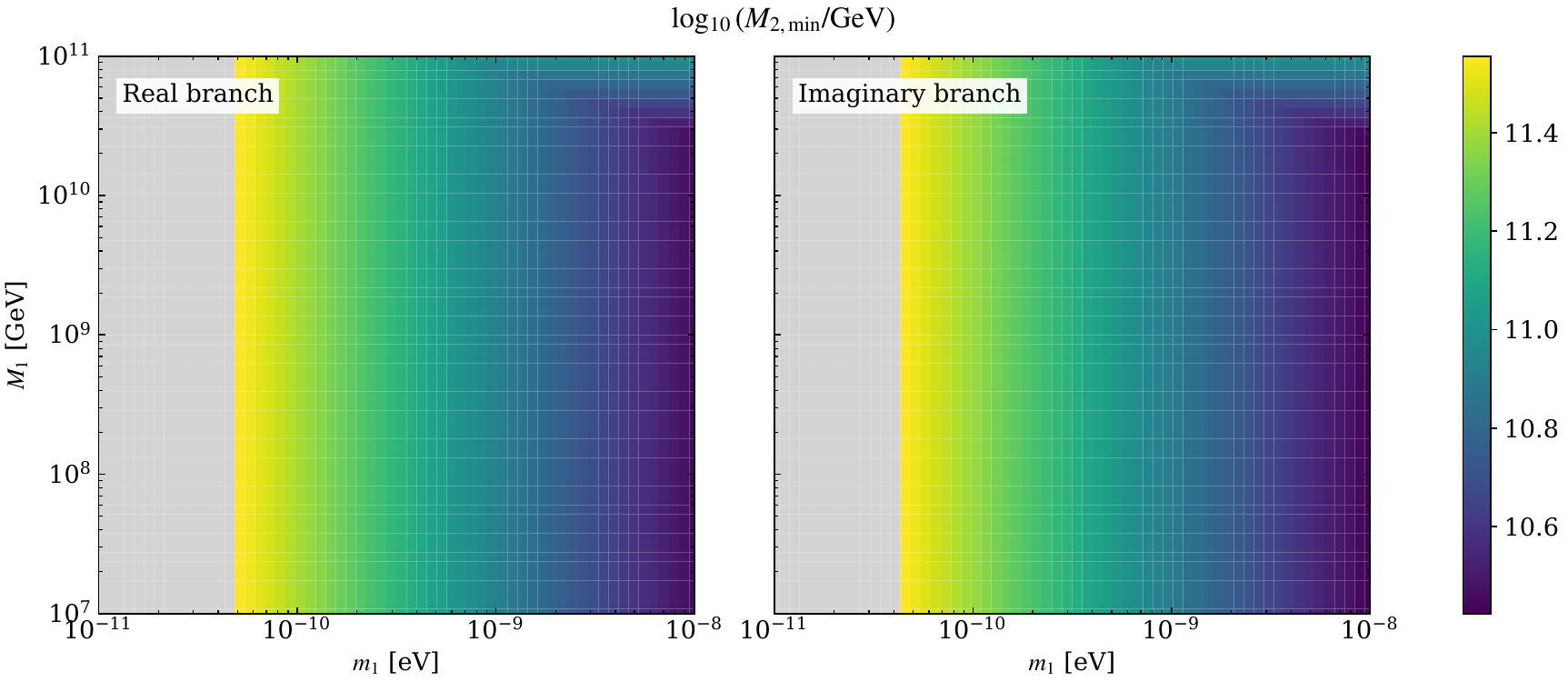}
\caption{Minimum $N_2$ mass $M_{2,\min}$ required for successful purely flavored leptogenesis on the $(m_1,M_1)$ plane in Case I, for the real (left) and purely imaginary (right) CI branches. The PMNS phases $\delta$ and $\sigma$ are varied freely, and the RHN mass ratio is fixed to $M_3=10M_2$. Grey regions indicate that no solution reproducing the observed baryon asymmetry $Y_B^{\rm obs}$ was found.}
\label{fig:n1_pure}
\end{figure}
Figure~\ref{fig:n1_pure} presents the results of $M_{2,\min}$ for both CI branches over the ranges $10^{-11}\leq m_1/\mathrm{eV}\leq10^{-8}$ and $10^7\leq M_1/\mathrm{GeV}\leq10^{11}$. As in the unflavored case, both branches exhibit nearly vertical colour bands, indicating that the required $M_2$ depends predominantly on $m_1$ and only weakly on $M_1$. The value of $M_{2,\min}$ decreases from a few $10^{11}\GeV$ near the lower edge of the viable $m_1$ range to a few $10^{10}\GeV$ at $m_1\simeq10^{-8}\eV$. This behaviour is consistent with the approximate scaling $M_{2,\min}\propto m_1^{-1/2}$ derived in Eq.~\eqref{eq:minimum_mass_scaling}, reflecting the dominant role of late entropy dilution in Case I.

Although the two branches exhibit a similar dependence on $m_1$, the purely imaginary branch remains viable down to somewhat smaller values of $m_1$. 
This difference reflects the combined dependence of the flavor-dependent CP asymmetries and washout efficiencies on the CI angle. In particular, the two branches differ both in the CP sources given in Eq.~\eqref{eq:pure_branches} and in the flavor projectors governing differential washout.

A particularly important feature of Figure~\ref{fig:n1_pure} is the appearance of a lower boundary of the viable $m_1$ range at several $10^{-11}\eV$. 
This is because as $m_1$ decreases, the increasing entropy release requires a larger $M_2$ to compensate for the dilution in the final baryon asymmetry. 
However, purely flavored leptogenesis also requires the tau Yukawa interaction to be in equilibrium. As discussed in Sec.~\ref{sec:cosmo_impacts}, this requirement imposes an upper limit on $M_2$ through the upper boundary of the two-flavor regime, $M_2\leq T_\tau^*$.

For asymmetry generation during approximate RD, Eq.~\eqref{eq:mass_scaling_2F} therefore implies the schematic condition 
$Y_B^{\rm obs}\lesssim M_{2,\rm max}^{2\mathrm F}\sqrt{m_1}\,\mathcal G_{2\mathrm F,\max}^{\mathrm I,\mathcal B}$, where $M_{2,\rm max}^{2\mathrm F}$ denotes the upper boundary of the two-flavor regime and $\mathcal G_{2\mathrm F,\max}^{\mathrm I,\mathcal B}$ is the maximum value of the corresponding efficiency and CP-asymmetry factor for each CI branch. Once the $N_2$ mass required to compensate for entropy dilution exceeds this upper boundary, the two flavors remain unresolved at $T=M_2$, and the vanishing total CP asymmetry prevents successful leptogenesis in the unflavored regime. Therefore, the viability of purely flavored leptogenesis in Case I is governed by the competition between late entropy dilution and the restricted mass interval in which the two flavors are resolved. This interplay constrains the lightest light-neutrino mass even when the flavor-regime boundaries remain close to their standard RD values.

\subsection{Leptogenesis with $\mu$--$\tau$ reflection symmetry}
\label{sec:sym1}
In Sec.~\ref{sec:pure_case1}, we investigated purely flavored leptogenesis with freely varying PMNS phases. We now consider a more predictive realization of this mechanism in which the low-energy CP phases and the high-energy Yukawa structure are constrained by an underlying flavor symmetry.
The near-maximal value of the atmospheric mixing angle $\theta_{23}$ motivates the consideration of a possible flavor symmetry in the neutrino sector~\cite{Esteban2024}. An attractive candidate is $\mu$--$\tau$ reflection symmetry, which combines the interchange of the muon and tau flavors with CP conjugation~\cite{HarrisonScott2002,XingZhao2016}. This symmetry naturally leads to a vanishing total decay CP asymmetry while allowing nonzero flavor-dependent CP
asymmetries. It therefore provides a more predictive framework for investigating purely flavored leptogenesis and its sensitivity to the cosmological expansion history.

\subsubsection*{A. Symmetry constraints}
In the flavor basis, $\mu$--$\tau$ reflection symmetry is defined through the following generalized CP transformations of the left-handed neutrino fields,
\begin{equation}
 \nu_e\longleftrightarrow\nu_e^c,\qquad
 \nu_\mu\longleftrightarrow\nu_\tau^c,\qquad
 \nu_\tau\longleftrightarrow\nu_\mu^c,
 \label{eq:mutau_field_transform}
\end{equation}
where the superscript $c$ denotes charge conjugation.

In the basis where the charged-lepton and RHN mass matrices are diagonal, the generalized CP transformation is characterized by a symmetric unitary matrix $X$ acting on the lepton doublets and a diagonal RHN CP-parity matrix $K_N$~\cite{XingZhao2016,Xing2023,MohapatraNishi2015,NishiFong2020,Zhao2017}. In the PMNS convention adopted in Eq.~\eqref{eq:pmns}, we use the equivalent representation
\begin{equation}
 X=\begin{pmatrix}
 1&0&0\\
 0&0&-1\\
 0&-1&0
 \end{pmatrix},\qquad
 K_N=\diag(\pm1,\pm1,\pm1).
\end{equation}

Invariance of the neutrino Yukawa interaction under this transformation requires
\begin{equation}
 Y_\nu=XY_\nu^*K_N.
 \label{eq:mutau_yukawa}
\end{equation}
Through the seesaw relation, the light neutrino mass matrix then satisfies $X^Tm_\nu X=m_\nu^*$ and takes the form
\begin{equation}
 m_\nu=\begin{pmatrix}
 A&B&-B^*\\
 B&C&D\\
 -B^*&D&C^*
 \end{pmatrix},
 \qquad A,D\in\mathbb R,\quad B,C\in\mathbb C.
\end{equation}

For nondegenerate light neutrino masses, the symmetry condition on $m_\nu$ implies $XU^*=UK_\nu$, where $K_\nu=\diag(\pm1,\pm1,\pm1)$. 
This further leads to the characteristic predictions
\begin{equation}
 \theta_{23}=\frac{\pi}{4},\qquad
 \delta=\pm\frac{\pi}{2},\qquad
 \rho,\sigma\in\{0,\pi/2\}.
\end{equation}

Substituing the CI parametrisation in Eq.~\eqref{eq:ci} into Eq.~\eqref{eq:mutau_yukawa} and using $XU^*=UK_\nu$, one can obtain the constraint on the $R$ matrix
\begin{equation}
 R^*=K_NR K_\nu,
 \label{eq:mutau_ci_constraint}
\end{equation}
where the light neutrino CP-parity matrix in our convention is given by
\begin{equation}
 K_\nu=\diag(e^{-2i\rho},e^{-2i\sigma},-1).
\end{equation}

For the CI rotations considered in this work, this condition correlates the real and purely imaginary branches introduced in Sec.~\ref{sec:pure_case1} with different values of the Majorana phase $\sigma$ and the RHN CP parities. The two branches considered here are summarized in Table~\ref{tab:reflection_branches}.
\begin{table}[htbp]
\centering
\caption{The two CI branches consistent with exact $\mu$--$\tau$ reflection symmetry considered in this work, for normal ordering, $\theta_R=a_R+ib_R$ and $\rho=0$. The indices $i$ and $j$ denote the two coupled RHNs specified in Table~\ref{tab:cases}.}
\label{tab:reflection_branches}
\begin{tabular}{lllll}
\toprule
Branch & $a_R$ & $b_R$ & $\sigma$ & $(\eta_i,\eta_j)$\\
\midrule
Real & variable & 0 & $\pi/2$ & $(-,-)$\\
Imaginary & 0 & variable & 0 & $(+,-)$\\
\bottomrule
\end{tabular}
\end{table}

The implications of $\mu$--$\tau$ reflection symmetry for leptogenesis follow directly from the Yukawa constraint in Eq.~\eqref{eq:mutau_yukawa}. 
In particular, the flavor-dependent decay CP asymmetries and flavor projectors satisfy $\varepsilon_{ie}=0$, $\varepsilon_{i\mu}=-\varepsilon_{i\tau}$ and $P_{i\mu}=P_{i\tau}$. The resulting baryon asymmetry therefore depends crucially on which charged-lepton flavors have been resolved during leptogenesis.

In the unflavored regime, the total decay CP asymmetry vanishes, $\varepsilon_i=0$, and no net $B-L$ asymmetry can be generated. 
In the fully resolved three-flavor regime, the muon and tau asymmetries are generated with equal magnitudes and opposite signs. Given that washout and spectator effects respect the interchange of the muon and tau flavours, their contributions still cancel each other throughout the evolution. In the two-flavor regime, however, the tau flavor is resolved while the electron and muon flavors remain coherent. The two CP asymmetries satisfy $\varepsilon_{i\perp}=-\varepsilon_{i\tau}$, whereas the corresponding flavor projectors obey $P_{i\perp}-P_{i\tau}=P_{ie}+P_{i\mu}-P_{i\tau}=P_{ie}$. Consequently, the two flavor directions experience different washout strengths. As illustrated by Eq.~\eqref{eq:flavour_charge}, this differential washout allows a nonzero total $B-L$ asymmetry to survive despite the vanishing total decay CP asymmetry.

\begin{figure}[htbp]
\centering
\includegraphics[width=0.87\textwidth] {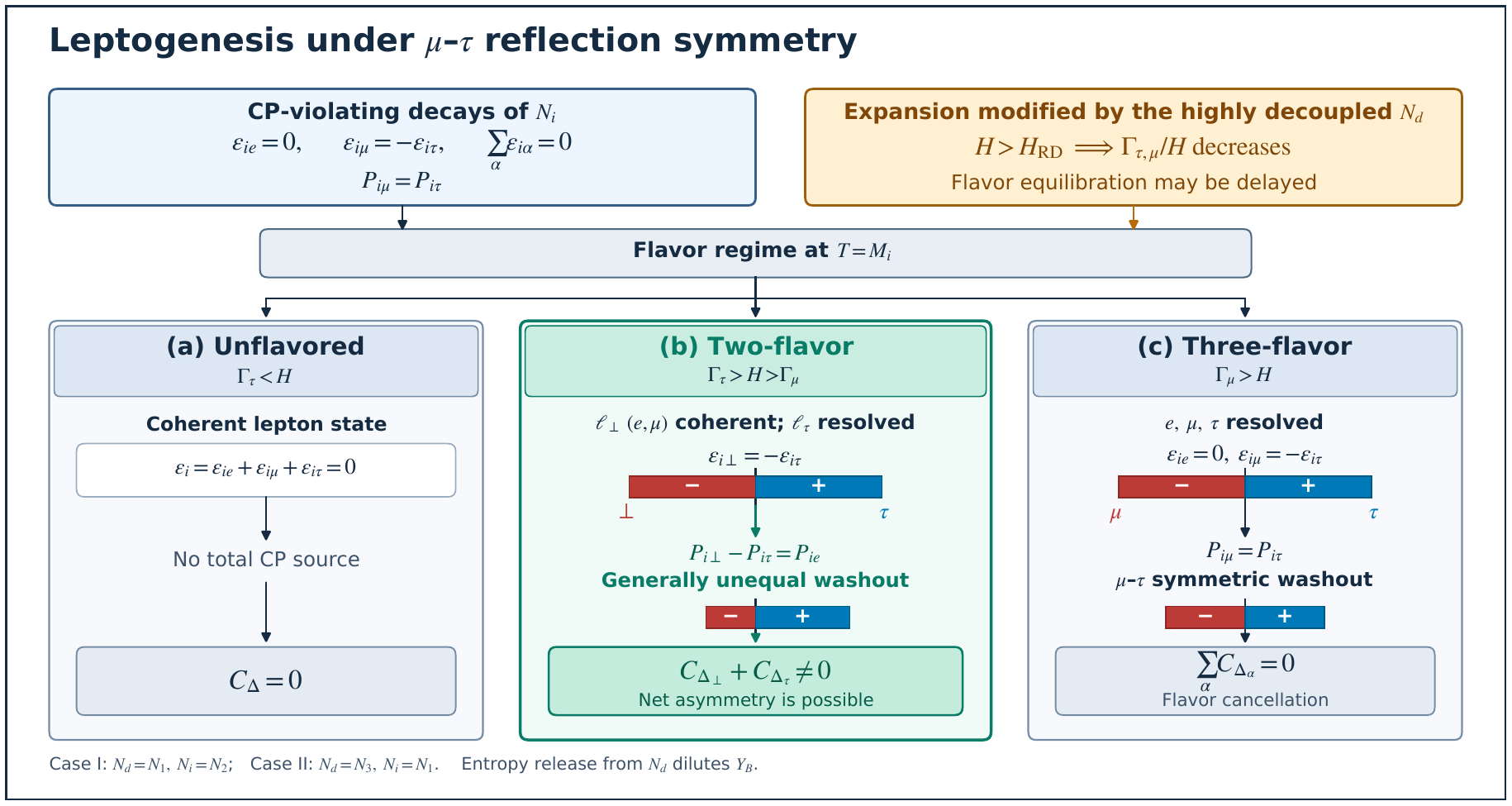}
\caption{Schematic illustration of leptogenesis under the $\mu$--$\tau$ reflection symmetry. The flavor regime is determined at $T=M_i$ according to Eq.~\eqref{eq:flavour}, accounting for the modification of the Hubble expansion rate by the highly decoupled RHN $N_d$. For vanishing initial asymmetries, the total comoving $B-L$ asymmetry vanishes in the unflavored (1F) regime and in the three-flavor (3F) regime with $\mu$--$\tau$ reflection symmetric washout and spectator effects. In the two-flavor (2F) regime, differential washout in the $\perp$ and $\tau$ directions can yield $C_{\Delta_\perp}+C_{\Delta_\tau}\neq0$ despite $\varepsilon_i=0$. The coloured bars schematically represent the flavor contributions before and after washout. Subsequent entropy injection from $N_d$ decays dilutes the surviving asymmetry yield.}
\label{fig:mutau_schematic}
\end{figure}

Successful leptogenesis under this symmetry therefore requires the asymmetry-generating RHN mass to lie within the two-flavor regime. 
As discussed in Sec.~\ref{sec:cosmo_impacts}, the enhanced expansion rate induced by a highly decoupled RHN can modify both boundaries of this regime. 
The viability of the mechanism is consequently sensitive to the timing of charged-lepton Yukawa equilibration relative to asymmetry generation. Figure~\ref{fig:mutau_schematic} illustrates this mechanism for both RHN decoupling scenarios.

\subsubsection*{B. $N_1$-decoupled scenario}
We now investigate whether leptogenesis under the $\mu$--$\tau$ reflection symmetry can reproduce the observed baryon asymmetry in the presence of late entropy
injection from $N_1$ decays. In Case I, the asymmetry is generated by $N_2$ decays, with $N_3$ contributing to the flavor-dependent CP asymmetries through loop corrections. For the reason analyzed above, we restrict the analysis to the two-flavor regime by requiring $\mathcal R_\tau\geq1$ and $\mathcal R_\mu<1$ at $T=M_2$, with both ratios evaluated in the modified cosmological background. For each CI branch in Table~\ref{tab:reflection_branches}, we impose $\theta_{23}=\pi/4$, $\delta=\pm\pi/2$ and the corresponding value of $\sigma$. We then solve Eqs.~\eqref{eq:comoving_generating} and~\eqref{eq:thermal} and evaluate the final baryon asymmetry using Eq.~\eqref{eq:yb}.

As discussed at the beginning of this section, asymmetry generation and entropy injection can be well separated in Case I. In this limit, the expansion rate during $N_2$ leptogenesis remains close to its RD value. The flavor-dependent CP asymmetries and differential washout therefore determine the asymmetry yield in approximately the same way as in the standard RD background. The subsequent decay of $N_1$ dilutes this yield, leading to
\begin{equation}
 Y_B^{\rm f}\simeq
 \frac{Y_{B,2\mathrm F}^{\mathrm{f},\RD}}
 {\Delta_S(x_f,x_{\rm fo})}.
 \label{eq:mutau_case1_dilution}
\end{equation}
Here $Y_{B,2\mathrm F}^{\mathrm{f},\RD}$ denotes the baryon asymmetry obtained in the standard RD background.
For a sufficiently prolonged eMD epoch, the approximate mass scaling in Eq.~\eqref{eq:mass_scaling_2F} therefore remains applicable to both $\mu$-$\tau$ reflection-symmetric CI branches.

\begin{figure}[htbp]
\centering
\includegraphics[width=0.93\textwidth] {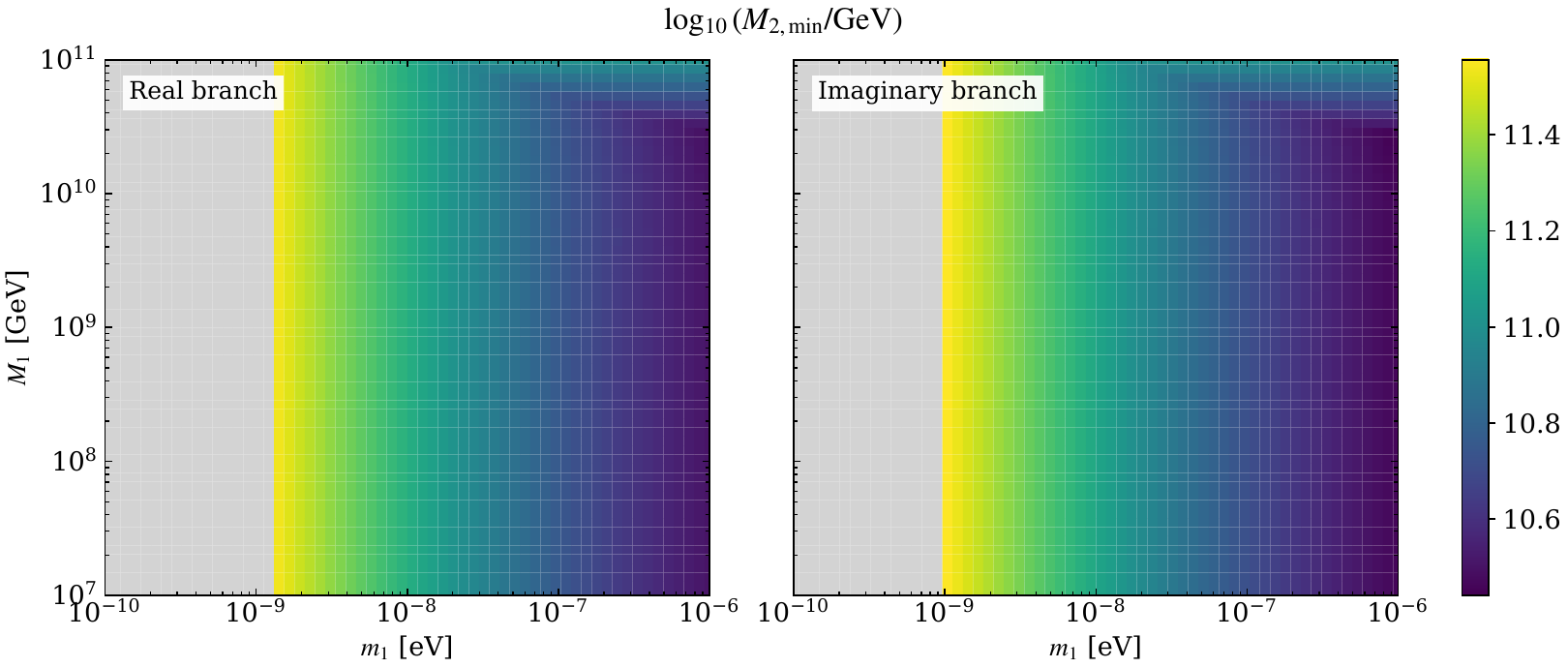}
\caption{Minimum $N_2$ mass $M_{2,\min}$ required for successful leptogenesis under the $\mu$--$\tau$ reflection symmetry on the $(m_1,M_1)$ plane in Case I, for the real (left) and purely imaginary (right) CI branches specified in Table~\ref{tab:reflection_branches}. We take $M_3=10M_2$, $\theta_{23}=\pi/4$ and $\delta=\pm\pi/2$, with $\sigma=\pi/2$ for the real branch and $\sigma=0$ for the purely imaginary branch. Grey regions indicate that no solution reproducing the observed baryon asymmetry $Y_B^{\rm obs}$ was found.}
\label{fig:n1_mutau}
\end{figure}

Figure~\ref{fig:n1_mutau} shows the minimum $N_2$ mass $M_{2,\min}$ required for successful leptogenesis on the $(m_1,M_1)$ plane for $10^{-10}\leq m_1/\eV\leq10^{-6}$ and $10^7\leq M_1/\GeV\leq10^{11}$. For both CI branches, the value of $M_{2,\min}$ ranges from a few $10^{10}\GeV$ to a few $10^{11}\GeV$. 
The nearly vertical colour bands indicate that $M_{2,\min}$ depends predominantly on $m_1$, reflecting the dominant role of entropy dilution. 

An important difference from the purely flavored scenario discussed in Sec.~\ref{sec:pure_case1} is the lower boundary of the viable $m_1$ range. 
Under the $\mu$--$\tau$ reflection symmetry, successful solutions appear for $m_1$ of order $10^{-9}\eV$ and above, compared with several $10^{-11}\eV$ when the PMNS phases are varied freely. This is because the symmetry fixes the low-energy CP phases up to discrete choices and correlates them with the allowed CI branches, thereby restricting the combinations of flavor-dependent CP asymmetries and washout efficiencies available for generating the baryon asymmetry.

As $m_1$ decreases, the increasing entropy dilution requires a larger $M_2$ to reproduce the observed baryon asymmetry. However, the upper boundary of the two-flavor regime, set by tau Yukawa equilibration, limits the extent to which this dilution can be compensated by increasing $M_2$. Once the required $N_2$ mass exceeds this boundary, the vanishing total decay CP asymmetry prevents successful leptogenesis in the unflavored regime.

\section{Leptogenesis with a highly decoupled $N_3$}
\label{sec:decoupled_n3}
We now turn to Case II, in which the heaviest RHN $N_3$ is highly decoupled. Following the index assignment in Table~\ref{tab:cases}, we take $(d,i,j)=(3,1,2)$. 
The $B-L$ asymmetry is generated by the out-of-equilibrium decays of $N_1$, with $N_2$ contributing to the decay CP asymmetries through loop corrections, while the long-lived $N_3$ modifies the cosmological expansion history. For definitenss, we fix $M_2=3M_1$ for unflavored leptogenesis, purely flavored leptogenesis, and leptogenesis under the $\mu$--$\tau$ reflection symmetry. For the wash-in leptogenesis benchmark, we take $M_2=10M_1$. In fact, the results are largely insensitive to the precise value of this mass ratio provided they are hierarchical.

An important distinction from the cosmological history discussed in Sec.~\ref{sec:decoupled_n1} is that the $N_3$-induced eMD epoch can overlap with the generation
and washout of the $B-L$ asymmetry. Consequently, the enhanced expansion rate can directly affect both the efficiency of leptogenesis and the equilibration of charged-lepton Yukawa interactions, in addition to the entropy dilution associated with $N_3$ decays.

\begin{figure}[ht]
\centering
\includegraphics[width=0.93\textwidth]{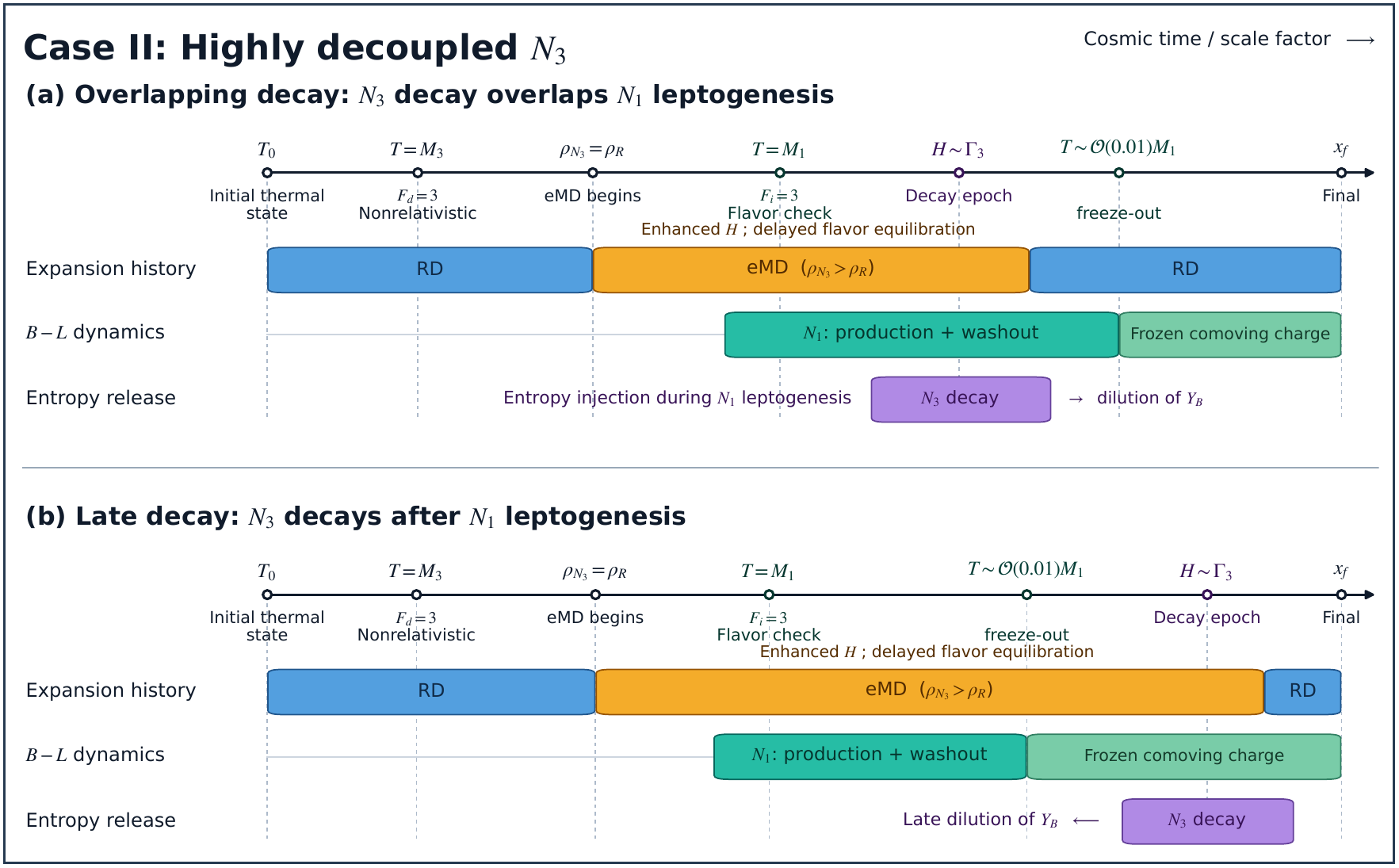}
\caption{Two representative cosmological histories in Case II with a highly decoupled $N_3$. (a) A significant fraction of the entropy from $N_3$ decays is released during $N_1$ leptogenesis. (b) The main entropy release occurs after the $B-L$ asymmetry has frozen out, although the expansion rate has already experience enhancement during asymmetry generation. In both panels, the flavor regime is determined at $T=M_1$, and $T\sim\mathcal{O}(0.01)M_1$ denotes freeze-out cutoff. The relative timing of the events is schematic and depends on the RHN masses, the initial abundance and the lifetime of $N_3$.}
\label{fig:n3_schematic}
\end{figure}

Figure~\ref{fig:n3_schematic} illustrates two representative cosmological histories distinguished by the timing of entropy injection relative to $N_1$ leptogenesis. In the first scenario, shown in Figure~\ref{fig:n3_schematic}(a), a significant fraction of the entropy is released while the $B-L$ asymmetry is being generated and washed out. The evolution of the radiation bath and the lepton asymmetry must therefore be treated simultaneously. In the second scenario, shown in Figure~\ref{fig:n3_schematic}(b), leptogenesis proceeds in a background with an enhanced expansion rate, while most of the entropy is released after the $B-L$ asymmetry has frozen out. In this case, the asymmetry generated in the modified cosmological background is subsequently diluted by $N_3$ decays.

The importance of this distinction can be illustrated with the help of the benchmarks discussed in Sec.~\ref{sec:cosmo_impacts}: For $m_1=10^{-12}\eV$ and $M_1=10^{11}\GeV$, increasing $M_3$ from $10^{13}\GeV$ to $10^{14}\GeV$ leaves the total entropy enhancement approximately unchanged at $\Delta_S(x_f,0)\simeq607$. However, the entropy enhancement after freeze-out cutoff decreases from approximately $415$ to $1.02$, as shown in Figure~\ref{fig:rhn_entropy_dilution}. This behaviour reflects the earlier decay of $N_3$ at larger $M_3$ for fixed $m_1$.

At the same time, the suppression factor $H_{\RD}/H$ at $T=M_1$ decreases from approximately $0.61$ to $0.23$, as shown in Figure~\ref{fig:rhn_decay_washout_suppression}, indicating a stronger modification of the decay and washout dynamics at this temperature. The enhanced expansion rate also delays charged-lepton Yukawa equilibration and shifts the boundaries of the flavor regimes, as illustrated in Figure~\ref{fig:n3_flavour_regimes}.

These examples demonstrate that cosmological histories with comparable total entropy enhancement can lead to substantially different conditions for leptogenesis.
In the following, we focus on the two histories illustrated in Figure~\ref{fig:n3_schematic} and investigate how the interplay among entropy dilution, modified decay and washout dynamics, and shifted flavor-regime boundaries affects the viability and parameter constraints of the different leptogenesis mechanisms.

\subsection{Unflavored leptogenesis}
\label{sec:unflavoured_case2}
We first consider unflavored leptogenesis, for which the total decay CP asymmetry is independent of the PMNS phases. As in Case I, this provides a reference for understanding the impact of the modified cosmological background before introducing flavor-dependent dynamics.

For $(d,i,j)=(3,1,2)$, Eqs.~\eqref{eq:eps_total}, \eqref{eq:width_general} and~\eqref{eq:widthd} imply $\varepsilon_1\propto M_1$ and $\Gamma_1\propto M_1^2$ for fixed $r_M=M_2/M_1=3$, CI parameters and light-neutrino masses. Although these scalings are analogous to those in Case I, the efficiency of leptogenesis can now depend explicitly on the RHN mass scale, since asymmetry generation and washout can occur during the $N_3$-induced eMD epoch.

To account for this dependence, we evolve the cosmological background and the $B-L$ asymmetry together using Eqs.~\eqref{eq:Ad}, \eqref{eq:QR}, \eqref{eq:comoving_generating} and~\eqref{eq:comoving_unflavoured}, with $r_d=r_3$ and $\mathcal H_d=\mathcal H_3$. As discussed in Sec.~\ref{sec:cosmo_impacts}, the enhanced expansion rate suppresses both the decay and washout coefficients at a given temperature. In addition, entropy injection from $N_3$ decays modifies the relation between the temperature and the scale factor. Using $z_1=M_1/T$, Eq.~\eqref{eq:bg} gives
\begin{equation}
 \frac{d\ln z_1}{dx}
 =1-\frac{1}{4Q_R}\frac{dQ_R}{dx}.
 \label{eq:case2_z_evolution}
\end{equation}
In the absence of entropy injection, $Q_R$ remains constant and the standard adiabatic relation $T\propto a^{-1}$ is recovered. During $N_3$ decay, the continuous transfer of energy to radiation increases $Q_R$ and slows the cooling of the thermal bath relative to adiabatic expansion. 
The use of $x=\ln a$ as the evolution variable automatically accounts for this modified cooling law.

The influence of the modified background on asymmetry generation and washout can be understood from the formal solution of the Boltzmann equations. For a vanishing initial $B-L$ asymmetry, the auxiliary variable $L$ introduced in Sec.~\ref{sec:kinetic_framework} satisfies
\begin{equation}
 L(x_f)=\int_0^{x_f} J_1(x)
 \exp\!\left[-\int_x^{x_f}W_1(x')\,dx'\right]dx,
 \label{eq:case2_efficiency_integral}
\end{equation}
with $C_\Delta(x_f)=-\varepsilon_1 L(x_f)$.

The integrand in Eq.~\eqref{eq:case2_efficiency_integral} contains two competing effects: The source term $J_1=D_1(A_1-A_1^{\rm eq})$ depends on both the decay coefficient and the departure of $N_1$ from equilibrium. Although a larger Hubble expansion rate suppresses $D_1$, it can also increase the departure from equilibrium, so the corresponding change in $J_1$ is not determined by the suppression of $D_1$ alone. Meanwhile, a smaller washout coefficient $W_1$ is favorable to the survival of the previously generated asymmetry. The resulting efficiency therefore depends on the combined evolution of the source and washout terms throughout leptogenesis.

To distinguish these dynamical effects from the final entropy dilution, we compare the baryon asymmetries obtained in the modified and standard RD backgrounds for identical parameters. For the same initial comoving entropy, Eq.~\eqref{eq:yb} gives
\begin{equation}
 \frac{Y_B^{\mathrm{f},\eMD}}
 {Y_B^{\mathrm{f},\RD}}
 =
 \frac{C_\Delta^{\eMD}(x_f^{\eMD})}
 {C_\Delta^{\RD}(x_f^{\RD})}
 \frac{1}{\Delta_S(x_f^{\eMD},0)}.
 \label{eq:case2_yield_comparison}
\end{equation}
For identical nonzero CP asymmetries in the unflavored regime, the ratio of comoving asymmetries reduces to $L^{\eMD}(x_f^{\eMD})/L^{\RD}(x_f^{\RD})$. The more general expression in Eq.~\eqref{eq:case2_yield_comparison} also applies to flavored leptogenesis. Otherwise, the two yields must be compared directly.
Eq.~\eqref{eq:case2_yield_comparison} separates the modification of the accumulated comoving $B-L$ asymmetry from the increase in the final comoving entropy.
An enhancement of the surviving comoving asymmetry does not necessarily lead to a larger final baryon asymmetry, since it may be outweighed by entropy dilution.

The departure from the approximate mass scaling obtained in Case I can be further understood from the decay parameter. During matter domination, before significant entropy injection, the relative energy density of $N_3$ satisfies $r_3(T)\simeq T_{\rm dom}/T$, as discussed in Sec.~\ref{sec:cosmo_impacts}. If $r_3(M_1)\gg1$, Eq.~\eqref{eq:general_decay_parameter} reduces to
\begin{equation}
 K_1^{\eMD}\simeq
 \frac{\widetilde m_1}{m_*}
 \sqrt{\frac{M_1}{T_{\rm dom}}}.
 \label{eq:case2_md_decay_scaling}
\end{equation}
For the adopted thermal initial abundance, one has $T_{\rm dom}\propto M_3$. Consequently, the decay parameter scales as $K_1^{\eMD}\propto\sqrt{M_1/M_3}$, whereas its RD value $K_1^{\RD}=\widetilde m_1/m_*$ is independent of $M_1$.

Furthermore, the decay width $\Gamma_3\propto M_3^2m_1$ determines the timing of entropy injection and the restoration of RD. The efficiency of leptogenesis can therefore depend on both $m_1$ and $M_3$, even when the total entropy enhancement still approximately follows $\Delta_S\propto m_1^{-1/2}$. The simple scaling $Y_B^{\rm f}\propto M_1\sqrt{m_1}$ derived for Case I is recovered in the limit of approximately RD asymmetry generation followed by well-separated entropy injection from a prolonged eMD epoch.

We determine the minimum $N_1$ mass $M_{1,\min}$ required for successful leptogenesis using the optimization procedure presented in Eq.~\eqref{eq:scan_minimum}. For each pair $(m_1,M_3)$, we restrict the analysis to the unflavored regime by requiring $\mathcal R_\tau(M_1)<1$, in accordance with Eq.~\eqref{eq:flavour}, and impose the RHN mass hierarchy $M_1<M_2<M_3$. Given the choice of $M_2=3M_1$, the latter condition implies $M_1<M_3/3$.

\begin{figure}[htbp]
\centering
\includegraphics[width=0.59\textwidth] {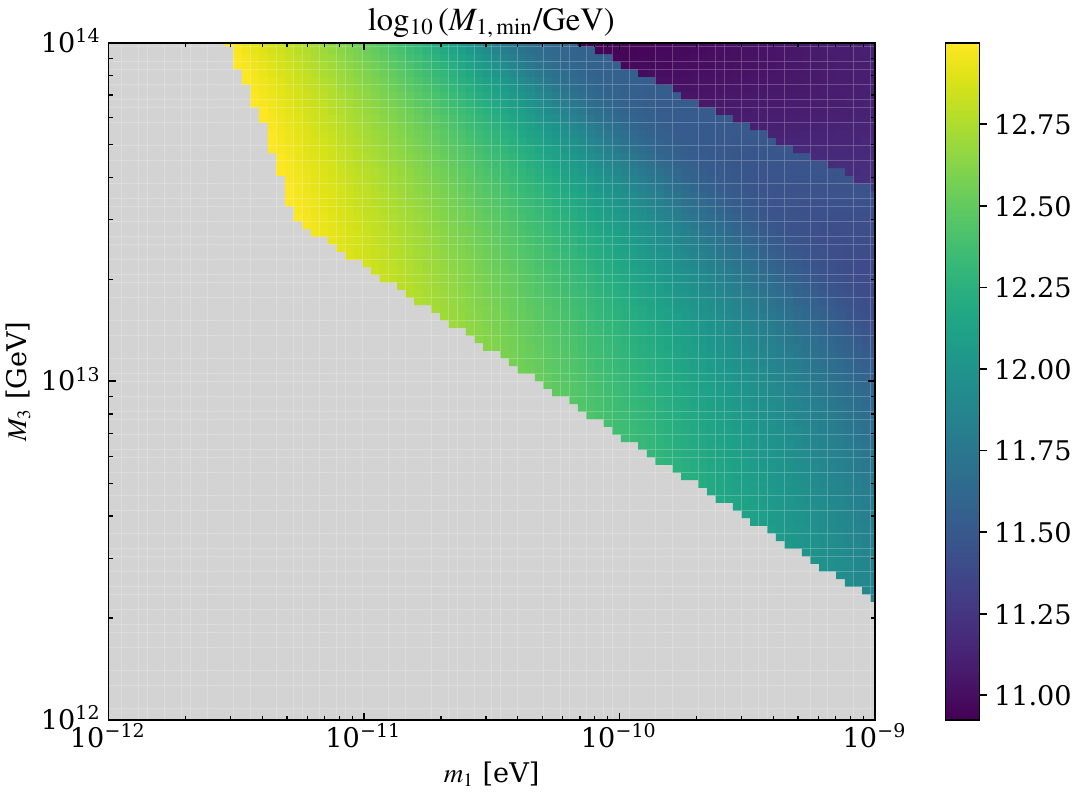}
\caption{Minimum $N_1$ mass $M_{1,\min}$ required for successful unflavored leptogenesis on the $(m_1,M_3)$ plane in Case II, with a highly decoupled $N_3$ and $M_2=3M_1$.
Grey regions indicate that no solution reproducing the observed baryon asymmetry $Y_B^{\rm obs}$ was found.}
\label{fig:n3_1f}
\end{figure}
Figure~\ref{fig:n3_1f} shows $M_{1,\min}$ over the ranges $10^{-12}\leq m_1/\mathrm{eV}\leq10^{-9}$ and $10^{12}\leq M_3/\mathrm{GeV}\leq10^{14}$. 
The $M_{1,\min}$ decreases from nearly $10^{13}\GeV$ near the lower edge of the viable $m_1$ range to approximately $10^{11}\GeV$ in the upper-right region of the parameter plane. Compared with the nearly vertical colour bands in Figure~\ref{fig:n1_1f}, the distribution exhibits a pronounced dependence on both $m_1$ and $M_3$, reflecting the additional influence of the modified expansion history on leptogenesis.

The inclined boundary of the grey region can be understood from the competition between entropy dilution and the RHN mass hierarchy. As shown in Figure~\ref{fig:rhn_entropy_dilution}(a), decreasing $m_1$ increases the total entropy enhancement, approximately as $m_1^{-1/2}$ for a prolonged eMD epoch. 
Since $\varepsilon_1\propto M_1$, compensating for stronger dilution requires a larger $M_1$. However, the mass hierarchy imposes an upper limit $M_1<M_3/3$, thereby restricting the maximum attainable CP asymmetry for fixed $M_3$.

In the limit of approximately RD asymmetry generation followed by late entropy injection, the scaling $M_{1,\min}\propto m_1^{-1/2}$ gives the reference condition $M_3\gtrsim3M_{1,\min}\propto m_1^{-1/2}$. This relation accounts qualitatively for the inclination of the grey boundary. Its precise location also depends on the modified decay and washout dynamics and the requirement that leptogenesis occur in the unflavored regime.

A further feature of Figure~\ref{fig:n3_1f} is the sharp decrease in $M_{1,\min}$ in the upper-right region of the parameter plane. To understand its origin, we examine the maximum baryon asymmetry attainable for each admissible value of $M_1$. For a given CP-parameter branch and flavor prescription $\mathcal B$, we define
\begin{equation}
 F_{\mathcal B}(M_1;m_1,M_3)\equiv
 \frac{\max_{\boldsymbol\xi\in\mathcal B}
 Y_B^{\rm f}(m_1,M_3,M_1;\boldsymbol\xi)}
 {Y_B^{\rm obs}} .
 \label{eq:n3_envelope}
\end{equation}
Successful leptogenesis requires $F_{\mathcal B}\geq1$. According to Eq.~\eqref{eq:scan_minimum}, $M_{1,\min}$ is the lower edge of the first admissible $M_1$ interval satisfying this condition.

Although the decay CP asymmetry increases linearly with $M_1$, the efficiency of leptogenesis can vary substantially with $M_1$ through the modified expansion and entropy injection history. Consequently, the maximum attainable baryon asymmetry need not be a monotonic function of $M_1$. Several disconnected $M_1$ intervals can satisfy $F_{\mathcal B}\geq1$, and the appearance of a new interval at lower masses can produce an abrupt decrease in $M_{1,\min}$ even when the underlying asymmetry yield varies smoothly.

\begin{figure}[!htbp]
\centering
\includegraphics[width=0.65\textwidth]{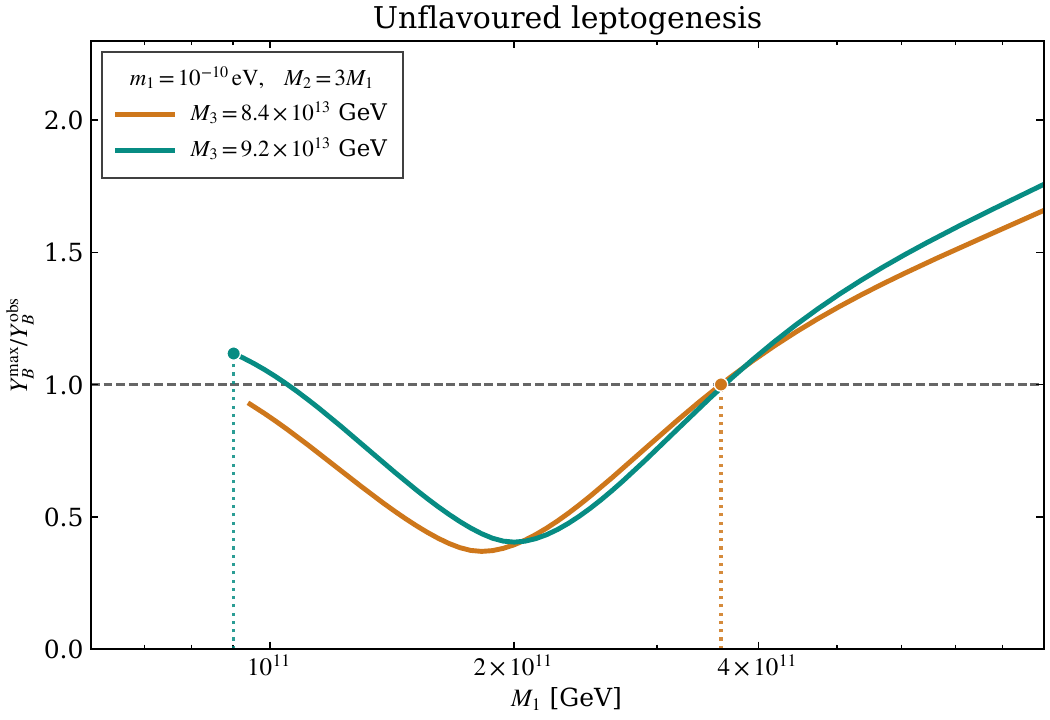}
\caption{Maximum attainable baryon asymmetry, normalized to the observed value, as a function of $M_1$ for unflavored leptogenesis at $m_1=10^{-10}\eV$ and $M_2=3M_1$. The orange and green curves correspond to $M_3=8.4\times10^{13}\GeV$ and $M_3=9.2\times10^{13}\GeV$, respectively. The horizontal dashed line denotes $Y_B^{\max}/Y_B^{\rm obs}=1$. The dots and vertical dotted lines indicate the smallest accepted $N_1$ masses. For the green curve, the observed asymmetry can already be reproduced at the first sampled mass in the unflavoured regime.}
\label{fig:n3_1f_slice}
\end{figure}
Figure~\ref{fig:n3_1f_slice} illustrates this behaviour along the $m_1=10^{-10}\eV$ slice of Figure~\ref{fig:n3_1f}. For example, for $M_3=8.4\times10^{13}\GeV$, the orange curve starts at $F_{\mathcal B}\simeq0.93$ near the lower boundary of the unflavored regime. It subsequently decreases to approximately $0.37$ at $M_1\simeq1.8\times10^{11}\GeV$ before increasing and reaching unity at $M_1\simeq3.6\times10^{11}\GeV$. The latter value therefore determines the minimum $M_1$ mass required for successful leptogenesis.
For $M_3=9.2\times10^{13}\GeV$, the green curve exhibits a similar nonmonotonic behaviour, and the high $M_1$ crossing remains close to $3.6\times10^{11}\GeV$. However, an additional viable interval appears at lower $M_1$, extending approximately from $9.0\times10^{10}\GeV$ to $1.05\times10^{11}\GeV$. At the first sampled mass satisfying the unflavored condition $\mathcal R_\tau(M_1)<1$, the maximum attainable asymmetry yield already reaches $F_{\mathcal B}\simeq1.12$. The lower boundary of the unflavored regime therefore determines $M_{1,\min}$ in this case. An increase of less than $10\%$ in $M_3$ thus reduces $M_{1,\min}$ by approximately a factor of four.

The emergence of this low $M_1$ interval can be understood in terms of the three physical effects discussed in Sec.~\ref{sec:cosmo_impacts}. First, for fixed $m_1$, the total entropy enhancement is nearly independent of $M_3$ for a prolonged eMD epoch. Nevertheless, the timing of entropy injection relative to asymmetry generation changes with $M_3$, modifying the cooling law in Eq.~\eqref{eq:case2_z_evolution}. Second, the enhanced expansion rate changes both the source term and the integrated washout in Eq.~\eqref{eq:case2_efficiency_integral}, leading to a $M_1$-dependent efficiency. Finally, delayed tau Yukawa equilibration lowers the minimum $M_1$ at which the unflavored description applies.

These results demonstrate that, in Case II, the minimum RHN mass required for successful unflavored leptogenesis is determined by the interplay among entropy injection, the efficiency of asymmetry generation and washout, and the location of the flavor-regime boundary. The same effects are expected to be particularly important for leptogenesis mechanisms that crucially rely on flavor-dependent dynamics, which we investigate in the following subsections.

\subsection{Purely flavored leptogenesis}
\label{sec:flavoured_case2}
We now turn to purely flavored leptogenesis in Case II. As discussed in Sec.~\ref{sec:pure_case1}, this mechanism relies on the interplay between flavor-dependent CP asymmetries and differential washout. In the two-flavor regime, the purely flavored limit corresponds to $\varepsilon_1=0$ but with $\varepsilon_{1\perp}=-\varepsilon_{1\tau}\neq0$. A net $B-L$ asymmetry can therefore arise if the two flavor asymmetries experience different washout efficiencies, as illustrated by Eqs.~\eqref{eq:flavour_charge} and~\eqref{eq:flavour_efficiency}.

An important distinction from unflavored leptogenesis is that washout plays a crucial role in generating a nonzero total asymmetry. In the limit of negligible washout in both flavor directions, the two flavor efficiencies approach the same value, $L_\tau\simeq L_\perp$, leading the equal and opposite flavor contributions to cancel each other. Conversely, sufficiently strong washout in both directions can also suppress the surviving asymmetries. The enhanced expansion rate induced by $N_3$ can therefore either enhance or suppress purely flavored leptogenesis, depending on how it modifies the difference between the two flavor efficiencies.

To investigate this interplay, we consider the real and purely imaginary CI branches introduced in Eq.~\eqref{eq:pure_branches}. 
For each branch, we solve the Boltzmann equations \eqref{eq:comoving_generating} and~\eqref{eq:thermal} with $i=1$, retaining the full two-flavor spectator matrix in Eq.~\eqref{eq:thermal_spectators}. for fixed $r_M=M_2/M_1=3$, light neutrino masses, CI and PMNS parameters, the flavor-dependent CP asymmetries scale as $\varepsilon_{1\alpha}\propto M_1$, whereas the flavor projectors $P_{1\alpha}$ are independent of the overall mass scale of the two coupled RHNs. 
Factoring out the explicit mass dependence of the CP asymmetries and the final entropy enhancement, the final baryon asymmetry can be expressed as
\begin{equation}
 Y_B^{\rm f}=\frac{M_1}{\Delta_S(x_f,0)}
 \mathcal G_{\mathcal F}^{\rm II}
 (m_1,M_1,M_3;a_R,b_R,\delta,\sigma),
 \label{eq:case2_flavour_scaling}
\end{equation}
where $\mathcal G_{\mathcal F}^{\rm II}$ incorporates the flavor-dependent CP asymmetries per unit $M_1$, the corresponding flavor efficiencies and sphaleron conversion efficiency.

In Case I, the flavor efficiencies are approximately independent of the overall RHN mass scale. In Case II, however, the enhanced expansion rate and the timing of entropy injection relative to $N_1$ leptogenesis can modify both asymmetry generation and differential washout. Consequently, $\mathcal G_{\mathcal F}^{\rm II}$ depends explicitly on $M_1$ and $M_3$, as well as on $m_1$, and the simple mass scaling derived in Eq.~\eqref{eq:mass_scaling_2F} no longer holds in general.

In addition to these modifications of the flavor efficiencies, successful purely flavored leptogenesis requires the tau Yukawa interaction to be in equilibrium. Following Eq.~\eqref{eq:flavour}, we impose $\mathcal R_\tau(M_1)\geq1$. Using Eq.~\eqref{eq:flavour_rates}, these conditions can be expressed as
\begin{equation}
 M_1\sqrt{1+r_3(M_1)} \leq T_{\tau,\RD}^*.
 \label{eq:pure_case2_window}
\end{equation} 
The modified expansion history therefore affects both the magnitude of the generated asymmetry and the RHN mass interval in which the flavor effects can operate.
For each CI branch, we determine the minimum $N_1$ mass $M_{1,\min}$ required for successful leptogenesis following Eq.~\eqref{eq:scan_minimum}, using the same CP-parameter domains as in Sec.~\ref{sec:pure_case1}. We impose the mass hierarchy $M_1<M_2=3M_1<M_3$ and retain only parameter points satisfying Eq.~\eqref{eq:pure_case2_window}. 

\begin{figure}[htbp]
\centering
\includegraphics[width=0.93\textwidth] {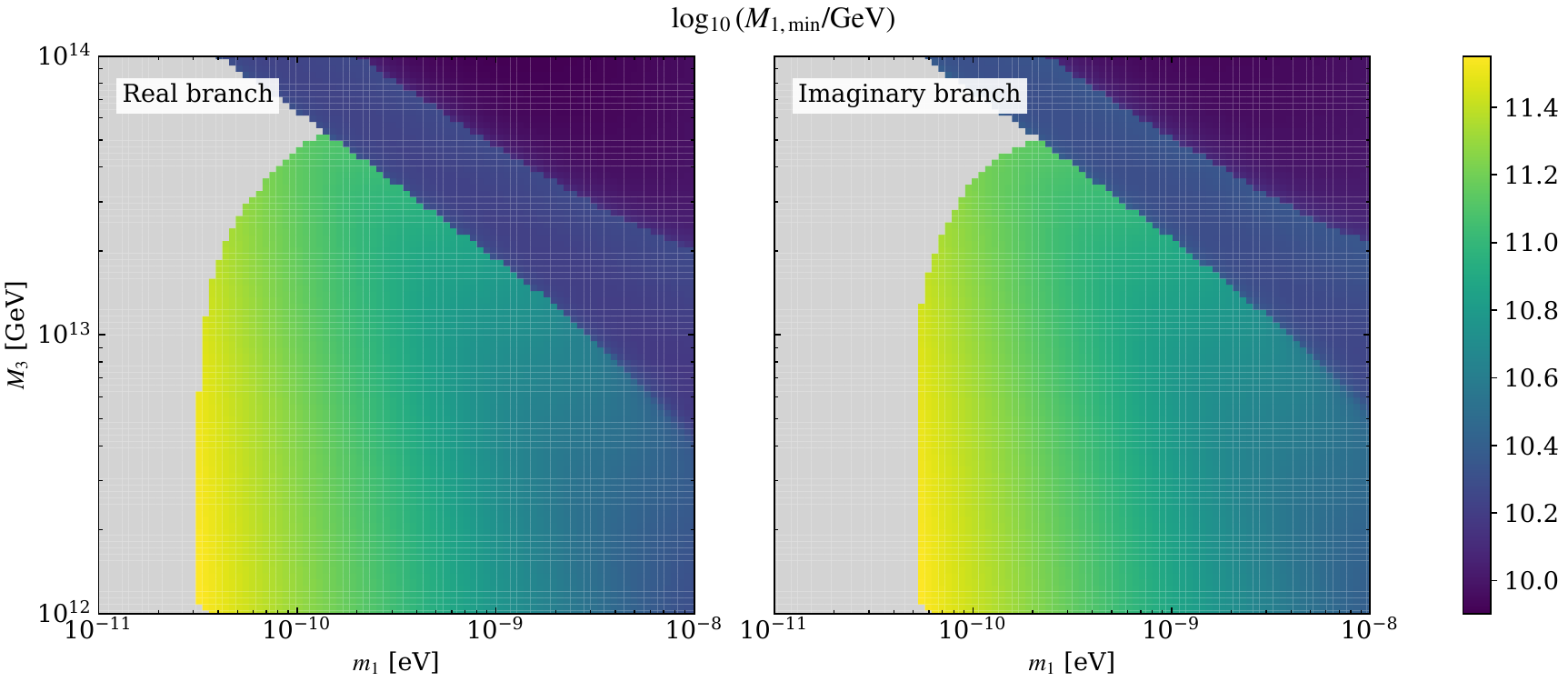}
\caption{Minimum $N_1$ mass $M_{1,\min}$ required for successful purely flavored leptogenesis on the $(m_1,M_3)$ plane in Case II, for the real (left) and purely imaginary (right) CI branches. The PMNS phases $\delta$ and $\sigma$ are varied freely, and the RHN mass ratio is fixed to $M_2=3M_1$. Grey regions indicate that no solution reproducing the observed baryon asymmetry $Y_B^{\rm obs}$ was found.}
\label{fig:n3_pure}
\end{figure}
Figure~\ref{fig:n3_pure} shows the minimum $N_1$ mass $M_{1,\min}$ required for successful leptogenesis for both CI branches over the ranges $10^{-11}\leq m_1/\mathrm{eV}\leq10^{-8}$ and $10^{12}\leq M_3/\mathrm{GeV}\leq10^{14}$. In both cases, the value of $M_{1,\min}$ decreases from a few $10^{11}\GeV$ near the lower edge of the viable $m_1$ range to approximately $10^{10}\GeV$ in the upper-right region of the parameter plane. Compared with the nearly vertical colour bands obtained in Case I, the distributions of $M_{1,\min}$ exhibit a pronounced dependence on $M_3$, reflecting the additional influence of the modified expansion history on flavor-dependent dynamics.

Although the two CI branches exhibit similar overall behaviour, the real branch admits a somewhat broader viable region. This difference reflects the combined dependence of the flavor-dependent CP asymmetries, flavor projectors and decay widths on the CI angle. In particular, Eq.~\eqref{eq:widthd} gives $\widetilde m_1=m_2\cos^2a_R+m_3\sin^2a_R$ for the real branch, such that $m_2\leq\widetilde m_1\leq m_3$. For the purely imaginary branch, one has $\widetilde m_1=m_2+(m_2+m_3)\sinh^2b_R$, which increases with $|b_R|$. The two branches therefore allow different combinations of CP asymmetries and flavor-dependent washout strengths.

The boundary of the grey region exhibits a nonmonotonic dependence on $M_3$. For relatively small $M_3$, the nearly vertical boundary reflects the increasing entropy dilution towards smaller $m_1$. As in Case I, compensating for stronger dilution requires a larger $M_1$. However, the RHN mass hierarchy $M_1<M_3/3$ and the upper boundary of the two-flavor regime restrict the extent to which $M_1$ can be increased.

For intermediate values of $M_3$, delayed tau Yukawa equilibration can further reduce the maximum $N_1$ mass compatible with the two-flavor regime. This effect can restrict the high $M_1$ solutions that would otherwise compensate for entropy dilution. For larger $M_3$, the varied timing of entropy injection and the modification of differential washout can allow successful leptogenesis at lower values of $M_1$, extending the viable region towards smaller $m_1$.

\begin{figure}[!htbp]
\centering
\includegraphics[width=0.99\textwidth] {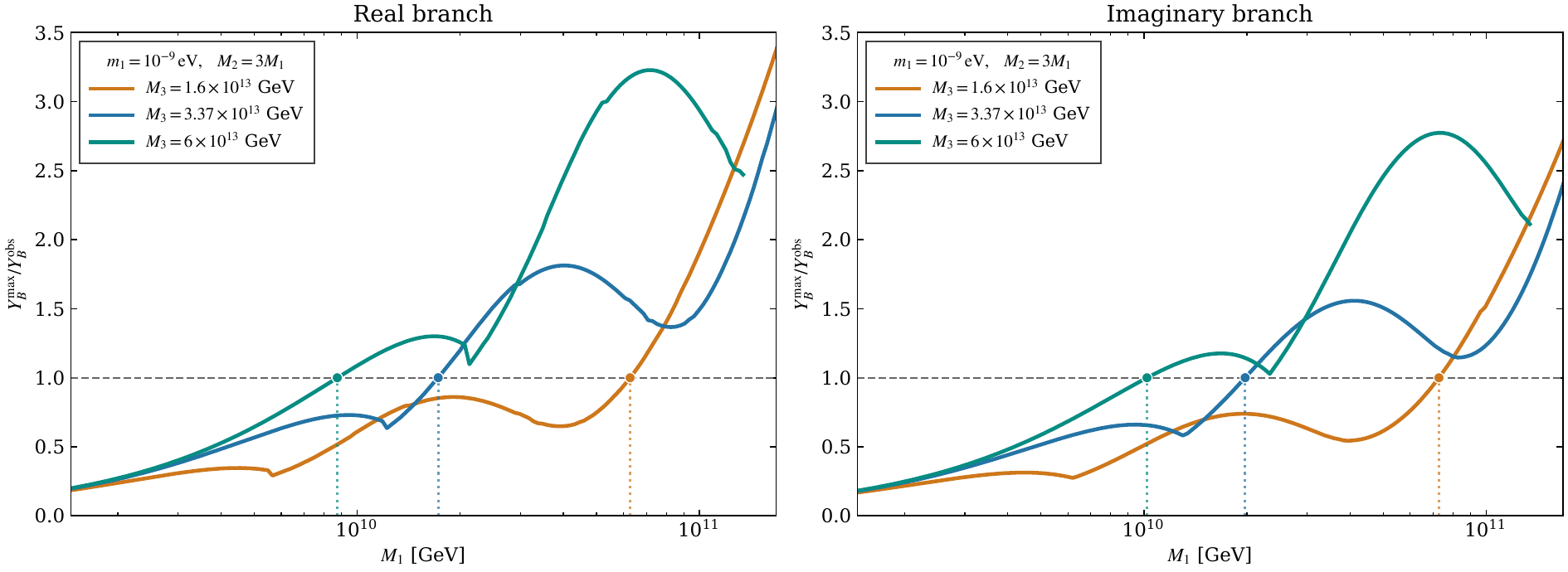}
\caption{Maximum attainable baryon asymmetry, normalised to the observed value, as a function of $M_1$ for purely flavored leptogenesis in the real (left) and purely imaginary (right) CI branches, with $m_1=10^{-9}\eV$ and $M_2=3M_1$. The orange, blue and green curves correspond to $M_3=(1.6,3.37,6.0)\times10^{13}\GeV$, respectively. The horizontal dashed line denotes $Y_B^{\max}/Y_B^{\rm obs}=1$. The dots and vertical dotted lines indicate the minimum $N_1$ masses required to reproduce the observed baryon asymmetry for each curve.}
\label{fig:n3_pure_slice}
\end{figure}

A further characteristic feature of Figure~\ref{fig:n3_pure} is the appearance of three distinct colour bands in both CI branches. To understand their origin, we examine the maximum attainable baryon asymmetry defined in Eq.~\eqref{eq:n3_envelope} along a fixed $m_1=10^{-9}\eV$ slice. Figure~\ref{fig:n3_pure_slice} shows the resulting dependence of $F_{\mathcal B}$ on $M_1$ for three representative values of $M_3$.

For $M_3=1.6\times10^{13}\GeV$, represented by the orange curves, both local maxima remain below the observed value. The larger of the two maxima reaches approximately $0.85$ in the real branch and $0.74$ in the purely imaginary branch. Successful leptogenesis is therefore achieved only at larger $M_1$, where the optimized baryon asymmetry rises above the observed value.
For $M_3=3.37\times10^{13}\GeV$, represented by the blue curves, the intermediate-mass peak increases to approximately $1.8$ and $1.6$ in the real and purely imaginary branches, respectively. The low-mass peak remains below unity. Consequently, the first crossing of the observed value shifts from the high-mass region to the rising side of the intermediate-mass peak, substantially reducing $M_{1,\min}$.
For $M_3=6.0\times10^{13}\GeV$, represented by the green curves, the low-mass peak also exceeds the observed value, reaching approximately $1.30$ in the real branch and $1.18$ in the purely imaginary branch. A further reduction of $M_{1,\min}$ therefore becomes possible.

In order of increasing $M_3$, the corresponding $M_{1,\min}$ are approximately
\begin{equation}
 M_{1,\min}^{\rm real}
 \simeq (6.3,1.7,0.87)\times10^{10}\GeV,
 \qquad
 M_{1,\min}^{\rm imag}
 \simeq (7.4,2.0,1.0)\times10^{10}\GeV.
 \label{eq:M1_min_real_imag}
\end{equation}
Thus, over the three benchmarks considered here, the value of $M_{1,\min}$ decreases by approximately a factor of seven in both CI branches. The three colour bands in Figure~\ref{fig:n3_pure} correspond to the different $M_1$ intervals in which the optimized baryon asymmetry first reaches the observed value.

The nonmonotonic behaviour of the optimized baryon asymmetry can be understood in terms of the three physical effects discussed in Sec.~\ref{sec:cosmo_impacts}. For fixed $m_1$, the total entropy enhancement depends only weakly on $M_3$ for a prolonged eMD epoch. Nevertheless, varying $M_3$ changes the timing of entropy injection relative to $N_1$ decays and inverse decays, thereby modifying the thermal history during asymmetry generation.

At the same time, the enhanced expansion rate modifies both the departure of $N_1$ from equilibrium and the washout experienced by each flavor direction. Given the condition of $\varepsilon_{1\perp}=-\varepsilon_{1\tau}$, the surviving $B-L$ asymmetry is particularly sensitive to the difference between the two flavor efficiencies. A reduction in washout can enhance this difference in some $M_1$ intervals while suppressing it in others. The resulting competition can lead to several local maxima in the attainable baryon asymmetry.

Finally, the shifted flavor-regime boundaries in Eq.~\eqref{eq:pure_case2_window} determine which parts of these curves are compatible with the flavored regime. Both local maxima occur within the same flavor regime. Their detailed origin also depends on the $M_1$ dependence of the optimized CI and PMNS parameters.

These results demonstrate that the viability of purely flavored leptogenesis in Case II depends on the interplay among entropy injection, differential washout and the modified flavor-regime boundaries. In particular, the enhancement of the Hubble expansion rate can substantially reduce the minimum RHN mass required for successful leptogenesis in certain regions of parameter space, despite the accompanying entropy dilution.

\subsection{Leptogenesis with $\mu$--$\tau$ reflection symmetry}
\label{sec:sym3}
In Sec.~\ref{sec:flavoured_case2}, we have investigated purely flavored leptogenesis with freely varying PMNS phases. We now examine how the additional constraints imposed by the $\mu$--$\tau$ reflection symmetry affect the viability of this mechanism.
Following Sec.~\ref{sec:sym1}, we consider the two $\mu$-$\tau$ reflection-symmetric CI branches specified in Table~\ref{tab:reflection_branches}, with $(i,j)=(1,2)$. Recall that the symmetry requires $\varepsilon_{1e}=0$, $\varepsilon_{1\mu}=-\varepsilon_{1\tau}$ and $P_{1\mu}=P_{1\tau}$. As illustrated in Figure~\ref{fig:mutau_schematic}, the total CP asymmetry vanishes in the unflavored regime, while the equal and opposite muon and tau asymmetries cancel each other in the fully resolved three-flavor regime.

In the two-flavor regime, however, the electron and muon flavors remain coherent, and the flavor projectors satisfy $P_{1\perp}-P_{1\tau}=P_{1e}$. Consequently, differential washout between the $\perp$ and $\tau$ directions can generate a nonzero total $B-L$ asymmetry despite the vanishing total decay CP asymmetry.
The viability of leptogenesis under the $\mu$--$\tau$ reflection symmetry therefore depends crucially on the RHN mass interval in which the two-flavor regime is realized.

In the $N_1$-decoupled scenario discussed in Sec.~\ref{sec:sym1}, the flavor-regime boundaries relevant for asymmetry generation remain approximately those of the standard RD background. In Case II, the enhanced expansion rate can modify both boundaries of the two-flavor regime. Delayed muon Yukawa equilibration can extend this regime towards lower values of $M_1$, where the three-flavour cancellation would otherwise occur. Conversely, delayed tau Yukawa equilibration can shift part of the original two-flavour domain into the unflavored regime, where the net lepton asymmetry would vanish.

The dependence of the two-flavor regime on the cosmological background can be understood analytically in the limit of strong matter domination before significant entropy injection. In this limit, one has $r_3(T)\gg1$ and $r_3(T)\simeq T_{\rm dom}/T$. The two-flavor condition then reduces to
\begin{equation}
 \frac{(T_{\mu,\RD}^*)^2}{T_{\rm dom}}<M_1\lesssim
 \frac{(T_{\tau,\RD}^*)^2}{T_{\rm dom}}.
\end{equation}
Since $T_{\rm dom}\propto M_3$ for the adopted thermal initial abundance, this relation illustrates how the mass of the decoupled RHN can affect the flavor conditions required for successful leptogenesis.

The above approximation applies only when the corresponding Yukawa interaction equilibrates during the adiabatic matter-dominated epoch. If equilibration occurs during significant entropy injection or after the restoration of RD, the threshold must be determined from the full cosmological evolution. We will do so with the numerically determined background throughout the analysis.

For each CI branch, we impose $\theta_{23}=\pi/4$ and $\delta=\pm\pi/2$, with $\sigma=\pi/2$ for the real branch and $\sigma=0$ for the purely imaginary branch. We fix $r_M=M_2/M_1=3$ and determine the minimum $N_1$ mass $M_{1,\min}$ required for successful leptogenesis according to Eq.~\eqref{eq:scan_minimum}, following the numerical procedure of Sec.~\ref{sec:flavoured_case2} with the additional symmetry constraints.

\begin{figure}[htbp]
\centering
\includegraphics[width=0.93\textwidth] {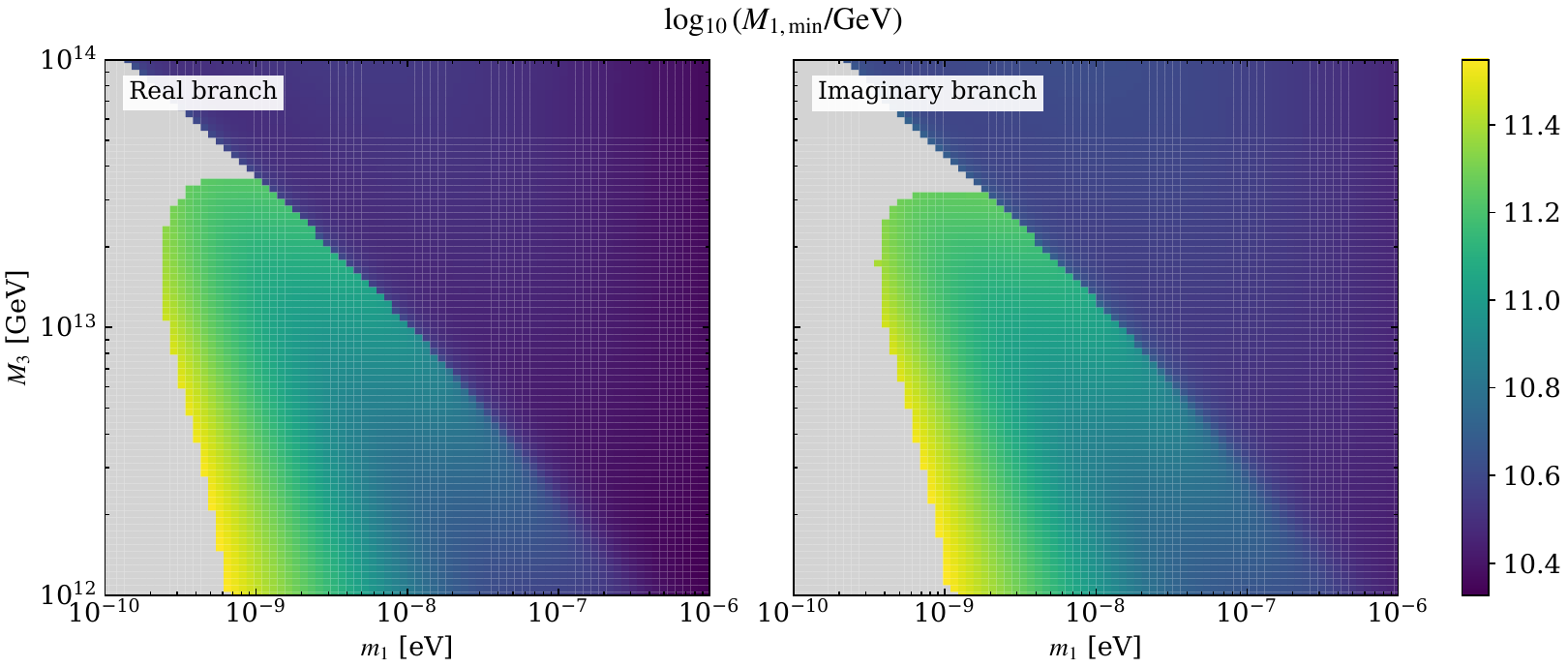}
\caption{Minimum $N_1$ mass $M_{1,\min}$ required for successful leptogenesis under the $\mu$--$\tau$ reflection symmetry on the $(m_1,M_3)$ plane in Case II, for the real (left) and purely imaginary (right) CI branches specified in Table~\ref{tab:reflection_branches}. We take $M_2=3M_1$, $\theta_{23}=\pi/4$ and $\delta=\pm\pi/2$, with $\sigma=\pi/2$ for the real branch and $\sigma=0$ for the purely imaginary branch. Grey regions indicate that no solution reproducing the observed baryon asymmetry $Y_B^{\rm obs}$ was found.}
\label{fig:n3_mutau}
\end{figure}
Figure~\ref{fig:n3_mutau} shows the results of $M_{1,\min}$ for both CI branches over the ranges $10^{-10}\leq m_1/\mathrm{eV}\leq10^{-6}$ and $10^{12}\leq M_3/\mathrm{GeV}\leq10^{14}$. In both branches, $M_{1,\min}$ generally decreases from a few $10^{11}\GeV$ near the lower edge of the viable $m_1$ range to a few $10^{10}\GeV$ at larger values of $m_1$. The real branch exhibits a somewhat broader viable region and generally requires a smaller $M_1$, reflecting the different combinations of flavor-dependent CP asymmetries and washout efficiencies allowed by the two $\mu$-$\tau$ reflection-symmetric CI branches.

For relatively small $M_3$, the increasing entropy dilution towards smaller $m_1$ requires a larger $M_1$ to reproduce the observed baryon asymmetry. However, the maximum admissible value of $M_1$ is restricted by both the RHN mass hierarchy $M_1<M_3/3$ and the upper boundary of the two-flavor regime. When the asymmetry generated within this mass interval is insufficient to compensate for the subsequent entropy dilution, successful leptogenesis becomes impossible. This accounts for the appearance of the grey regions at small $m_1$.

As $M_3$ increases, the enhanced expansion rate and the timing of entropy injection relative to $N_1$ leptogenesis modify the flavor-dependent washout efficiencies. The resulting $M_{1,\min}$ distribution exhibits a pronounced change of colour within the viable region, indicating a substantial reduction in the minimum $N_1$ mass required for successful leptogenesis. To understand the origin of this feature, we examine the maximum attainable baryon asymmetry defined in Eq.~\eqref{eq:n3_envelope} along the $m_1=10^{-8}\eV$ slice of Figure~\ref{fig:n3_mutau}.

\begin{figure}[!htbp]
\centering
\includegraphics[width=0.99\textwidth] {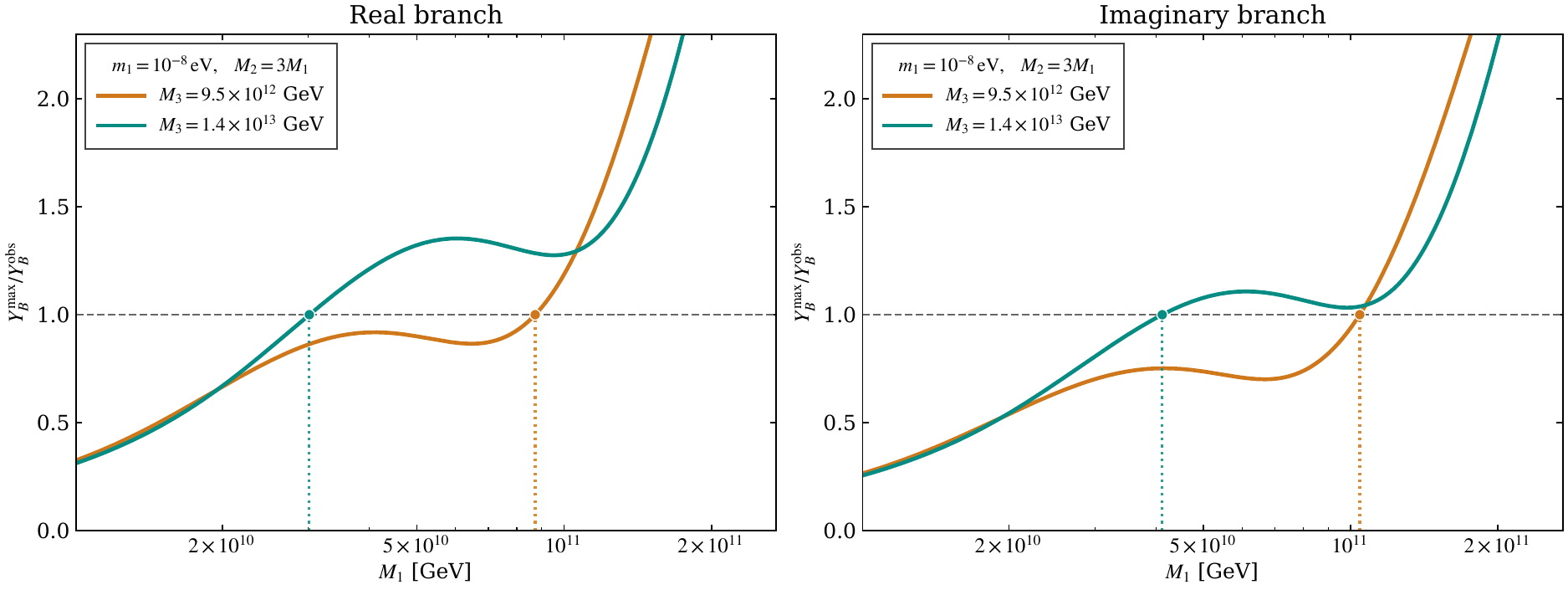}
\caption{Maximum attainable baryon asymmetry, normalised to the observed value, as a function of $M_1$ under the $\mu$--$\tau$ reflection symmetry at $m_1=10^{-8}\eV$ and $M_2=3M_1$. The left and right panels correspond to the real and purely imaginary CI branches, respectively. The orange and green curves correspond to $M_3=9.5\times10^{12}\GeV$ and $M_3=1.4\times10^{13}\GeV$. The horizontal dashed line denotes $Y_B^{\max}/Y_B^{\rm obs}=1$. The dots and vertical dotted lines indicate the minimum $N_1$ masses required to reproduce the observed baryon asymmetry for each curve.}
\label{fig:n3_mutau_slice}
\end{figure}
Figure~\ref{fig:n3_mutau_slice} illustrates the nonmonotonic dependence of the optimized baryon asymmetry on $M_1$ for two representative values of $M_3$. For $M_3=9.5\times10^{12}\GeV$, represented by the orange curves, the low-mass peak reaches approximately $0.92$ in the real branch and $0.75$ in the purely imaginary branch. In both cases, the maximum attainable asymmetry remains below the observed value throughout the low-mass peak. The observed baryon asymmetry is first reproduced on the subsequent high-mass rise, at $M_1\simeq8.7\times10^{10}\GeV$ and $1.04\times10^{11}\GeV$, respectively.

For $M_3=1.4\times10^{13}\GeV$, represented by the green curves, the low-mass peak increases to approximately $1.35$ in the real branch and $1.10$ in the purely imaginary branch. The first crossing of the observed value consequently shifts to the rising side of the low-mass peak, reducing the minimum viable $N_1$ masses to $3.0\times10^{10}\GeV$ and $4.1\times10^{10}\GeV$, respectively. The required $M_{1,\min}$ therefore decreases by factors of approximately $2.9$ and $2.5$ in the two branches. The purely imaginary branch is particularly sensitive to the height of the low-mass peak, whose maximum exceeds the observed value by only about $10\%$.

The origin of this reduction can be understood in terms of the physical effects discussed in Sec.~\ref{sec:cosmo_impacts}. For fixed $m_1$, the two benchmarks have nearly the same total entropy enhancement. Increasing $M_3$, however, changes the timing of entropy injection and the magnitude of the Hubble expansion rate during asymmetry generation and washout. These changes modify both the departure of $N_1$ from equilibrium and the integrated washout in the two flavor directions.

Under the $\mu$--$\tau$ reflection symmetry, the surviving $B-L$ asymmetry is sensitive to the difference between the two flavor efficiencies, as discussed in Sec.~\ref{sec:flavoured_case2}. The modified expansion and cooling history can enhance this difference in certain mass intervals, allowing the low-mass peak to reach the observed baryon asymmetry even when the total entropy enhancement remains nearly unchanged.

It is also instructive to examine the role of the modified flavor-regime boundaries in the two benchmarks. At $m_1=10^{-8}\eV$, increasing $M_3$ from $9.5\times10^{12}\GeV$ to $1.4\times10^{13}\GeV$ lowers the tau Yukawa equilibration temperature from approximately $2.93\times10^{11}\GeV$ to $2.66\times10^{11}\GeV$, compared with
$3.66\times10^{11}\GeV$ in the standard RD background. The muon Yukawa equilibration temperature, however, remains close to its RD value of $1.29\times10^9\GeV$ in both cases.

All four $M_{1,\min}$ values identified in Figure~\ref{fig:n3_mutau_slice} therefore lie within the two-flavor regime in both the standard and modified cosmological backgrounds. The reduction in $M_{1,\min}$ illustrated by these benchmarks reflects the modification of the leptogenesis dynamics and the timing of entropy injection.

More generally, delayed muon Yukawa equilibration can open a mass interval in which leptogenesis proceeds in the two-flavor regime despite the corresponding three-flavor cancellation in the standard RD background. However, the successful solutions obtained in Figure~\ref{fig:n3_mutau} lie above the standard RD muon equilibration threshold. The present results therefore do not establish successful leptogenesis in the newly accessible $3\mathrm F_{\RD}\to2\mathrm F_{\eMD}$ interval.

Nevertheless, these results demonstrate that the $\mu$--$\tau$ reflection symmetry is compatible with successful leptogenesis in the presence of an $N_3$-induced eMD epoch. The modified cosmological background can substantially alter the minimum RHN mass required to reproduce the observed baryon asymmetry through its impact on flavor-dependent dynamics, while the shifted flavor-regime boundaries determine the mass interval in which the mechanism can operate.

\subsection{Wash-in leptogenesis}
\label{sec:win3}
In Case II, the enhanced expansion rate induced by $N_3$ delays electron Yukawa equilibration. We investigate whether this delay opens a temperature window for wash-in leptogenesis at lower $N_1$ masses. In this mechanism, a primordial right-handed electron asymmetry biases the chemical potentials of the lepton and Higgs doublets. LNV reactions can then drive the plasma toward a nonzero $B-L$ asymmetry even in the absence of a CP-violating RHN decay source~\cite{Domcke2021}. We assume that the primordial asymmetry is already present, as may occur after axion inflation or primordial black hole evaporation~\cite{DomckeAxion2022,SchmitzXu2024}.

Wash-in leptogenesis requires the LNV reactions to be effective while the electron Yukawa interaction is still too slow to equilibrate the right-handed electron charge. To estimate when these conditions overlap, we compare the electron Yukawa rate $\Gamma_e(T)=c_e y_e^2T$ and the $N_1$ decay width $\Gamma_1$ of Eq.~\eqref{eq:width_general} with the Hubble rate. We use $\Gamma_1$ as a proxy for the strength of $N_1$-mediated LNV reactions. For each $M_1$ value, we identify the candidate wash-in leptogenesis window as the range of temperatures satisfying
\begin{equation}
 \Gamma_e(T)<H(T)<\Gamma_1(M_1).
 \label{eq:win_decay_proxy}
\end{equation}
As the Universe cools, the crossing $H(T)=\Gamma_1$ sets the upper edge of this estimated window, while electron Yukawa equilibration at $\Gamma_e(T_e^*)=H(T_e^*)$ sets its lower edge. A window exists only if the first crossing occurs at a higher temperature than the second.

We compare the results in the standard RD background with those in the expansion history induced by $N_3$ for $m_1=10^{-16}\eV$, $M_3=10^9\GeV$, $M_2=3M_1$ and $\theta_R=0.5+0.5i$. The parameter ranges we scan are $10^3\leq M_1/\mathrm{GeV}\leq10^7$ and $200\leq T/\mathrm{GeV}\leq10^8$. In the numerical calculations, we normalize the electron Yukawa rate to the RD equilibration temperature $T_{e,\RD}^*\simeq8.48\times10^4\GeV$ and use the same inputs in both backgrounds.

\begin{figure}[htbp]
\centering
\includegraphics[width=0.79\textwidth]{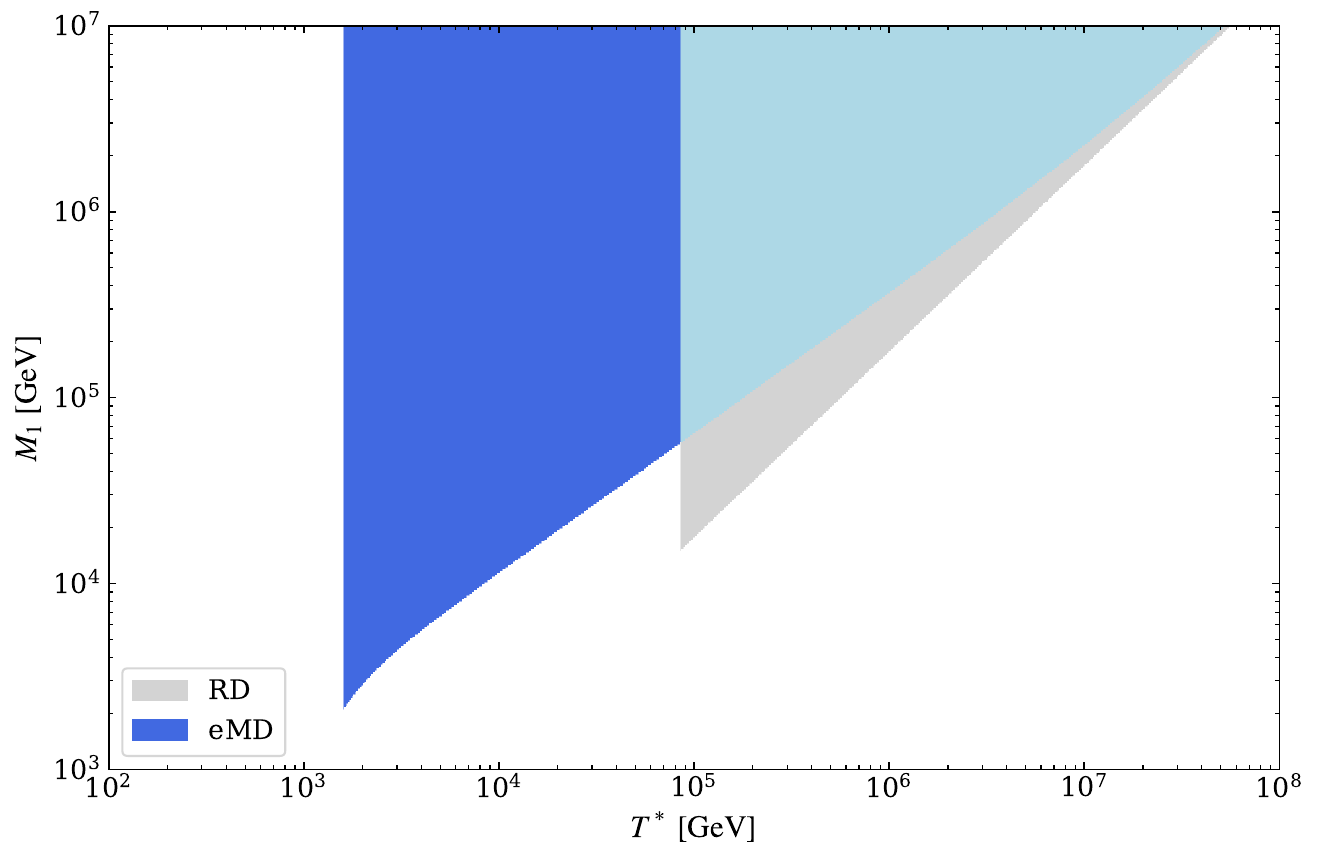}
\caption{Candidate wash-in windows on the $(T^{\ast},M_1)$ plane from Eq.~\eqref{eq:win_decay_proxy}. At fixed $M_1$, the RD window comprises the grey and light-blue regions, while the window in the $N_3$-modified background comprises the dark-blue and light-blue regions. Light blue marks the overlap. In the white region, neither background satisfies the criterion.}
\label{fig:win_decay}
\end{figure}

Figure~\ref{fig:win_decay} illustrates how the enhanced expansion rate shifts both edges of the window. The vertical boundary moves from $T_e^*\simeq8.48\times10^4\GeV$ in RD to $1.59\times10^3\GeV$ in the modified cosmological background. This delay allows the right-handed electron asymmetry to persist at lower temperatures, opening the dark-blue region. At the same time, a larger $H$ shifts the crossing $H(T)=\Gamma_1$ to lower temperatures for fixed $M_1$. Equivalently, since $\Gamma_1\propto M_1^2$ for fixed light neutrino masses and CI angle, a larger $M_1$ is required for fixed $T$ to satisfy $H(T)<\Gamma_1$. This explains the upward shift of the sloping boundary and the loss of the grey region.

For this benchmark, the delay in electron equilibration outweighs the shift of the upper edge near the minimum $N_1$ mass $M_{1,\min}$. The value of $M_{1,\min}$ decreases from approximately $15.2\,\mathrm{TeV}$ in RD to $2.14\,\mathrm{TeV}$ in the modified background. This factor-of-seven reduction applies only to the decay-width criterion. The width alone does not capture the thermal suppression of inverse decays, particularly for $T\ll M_1$. Establishing whether the observed BAU can be generated in this window requires a finite-rate treatment of electron charge relaxation and LNV reactions, as in the RD analysis of Ref.~\cite{MojahedSchmitzWilken2025}, together with the entropy release from $N_3$ decays.

\section{Conclusions}
\label{sec:conclusion}
In this work, we have investigated the implications of an eMD epoch induced by a highly decoupled RHN for leptogenesis in the type-I seesaw framework, 
assuming normal ordering of the light-neutrino masses. For the Yukawa structures considered here, the alignment of the highly decoupled RHN with the lightest 
light-neutrino relates its decay width to $m_1$, thereby connecting the duration of the eMD epoch to the absolute neutrino mass scale.

By employing a common formulation of the Boltzmann equations in terms of comoving variables, we have investigated three physical effects of the modified cosmological background. Entropy production from the late decay of the highly decoupled RHN dilutes the previously generated asymmetry; the enhanced Hubble expansion rate modifies the efficiencies of RHN decays and inverse-decay washout; and delayed charged-lepton Yukawa equilibration shifts the boundaries of the flavor regimes. 
We have examined how the interplay among these effects determines the viability and parameter constraints of unflavored leptogenesis, purely flavored leptogenesis and leptogenesis under the $\mu$--$\tau$ reflection symmetry.

When the lightest RHN $N_1$ is highly decoupled, the $B-L$ asymmetry can be generated by $N_2$ decays during an approximately RD epoch, with the subsequent entropy release from $N_1$ decays. In this regime, late entropy dilution constitutes the dominant cosmological effect. For a prolonged eMD epoch with well-separated asymmetry generation and entropy injection, the entropy enhancement scales approximately as $\Delta_S\propto m_1^{-1/2}$. Together with the linear dependence of the decay CP asymmetries on $M_2$, this leads to the approximate scaling $M_{2,\min}\propto m_1^{-1/2}$ for the minimum $N_2$ mass required for successful leptogenesis. 

Both the real and purely imaginary CI branches of purely flavored leptogenesis can reproduce the observed BAU despite entropy dilution. 
However, the upper boundary of the two-flavor regime limits the extent to which stronger dilution can be compensated by increasing $M_2$. 
The additional constraints imposed by the $\mu$--$\tau$ reflection symmetry further restrict the combinations of flavor-dependent CP asymmetries and washout efficiencies available for successful leptogenesis.

When the heaviest RHN $N_3$ is highly decoupled, the eMD epoch can overlap with the generation and washout of the $B-L$ asymmetry from $N_1$ decays. 
In this case, cosmological backgrounds with comparable total entropy enhancement can lead to substantially different final baryon asymmetries, depending on the timing of entropy injection and the magnitude of the expansion rate during leptogenesis. Consequently, the minimum $N_1$ mass $M_{1,\min}$ required for successful leptogenesis  exhibits a nontrivial dependence on both $m_1$ and $M_3$, and the simple mass scaling derived in the $N_1$-decoupled scenario generally breaks down.

A characteristic feature of the $N_3$-decoupled scenario is the nonmonotonic dependence of the maximum attainable baryon asymmetry on $M_1$. 
In particular, for purely flavored leptogenesis, the enhanced expansion rate modifies the difference between the two flavor efficiencies, which is essential for generating a net $B-L$ asymmetry when the total decay CP asymmetry vanishes. The resulting interplay among flavor-dependent CP asymmetries, differential washout and entropy injection can give rise to multiple local maxima in the optimized baryon asymmetry. As the cosmological background changes, the lowest $N_1$ mass at which the observed BAU can be reproduced can therefore shift between different mass intervals, accounting for the pronounced changes in the minimum RHN mass found in our numerical analysis.

The modification of flavor-regime boundaries is particularly important for leptogenesis under the $\mu$--$\tau$ reflection symmetry. 
For this symmetry, successful leptogenesis requires the tau flavor to be resolved while the electron and muon flavors remain coherent. 
Delayed muon Yukawa equilibration can extend this regime towards lower RHN masses, whereas delayed tau Yukawa equilibration can reduce its upper boundary. 
We find that the observed BAU can be reproduced under the $\mu$--$\tau$ reflection symmetry in the modified cosmological background. 
The successful solutions obtained in our analysis, however, lie above the standard RD muon Yukawa equilibration temperature. 
Successful leptogenesis in the newly accessible $3\mathrm F_{\RD}\to2\mathrm F_{\eMD}$ interval therefore remains to be established.
One possible way to achieve successful leptogenesis in this newly accessible mass interval is through resonant leptogenesis, where a quasi-degenerate RHN mass spectrum can significantly enhance the flavored CP asymmetries. This possibility deserves further investigation.

Finally, we have explored the implications of delayed electron Yukawa equilibration for wash-in leptogenesis. The enhanced expansion rate prolongs the protection of a primordial right-handed electron asymmetry while simultaneously suppressing RHN-mediated LNV interactions relative to cosmic expansion. For the illustrative benchmark considered here, the electron Yukawa equilibration temperature decreases from approximately $8.48\times10^4\GeV$ in the standard RD background to $1.59\times10^3\GeV$ in the modified background. The minimum RHN mass satisfying the adopted decay-width criterion correspondingly decreases from approximately $15.2\,\mathrm{TeV}$ to
$2.14\,\mathrm{TeV}$. These results identify a candidate region for wash-in leptogenesis at lower temperatures and smaller RHN masses.

Overall, our results demonstrate that a highly decoupled RHN can play a significant cosmological role in leptogenesis despite its negligible contribution to the generation of the light-neutrino masses and decay CP asymmetries. Through its influence on entropy production, asymmetry generation and washout, and charged-lepton Yukawa equilibration, such a state connects the absolute neutrino mass scale to the thermal history of the early Universe and to the conditions required for successful leptogenesis.

\vspace{1.0cm}

\underline{Acknowledgments} 

\vspace{0.2cm}
This work was supported in part by the National Natural Science Foundation of China under Grant Nos.~12475112 and 12447101, 
Liaoning Revitalization Talents Program under Grant No.~XLYC2403152.

\end{document}